%% file: FLM_revised.tex
\documentclass[lineno]{JFM-FLM_Au}

\usepackage{amsmath,amssymb,mathtools,bm}
\usepackage{booktabs,array}
\usepackage{graphicx}
\usepackage{hyperref}
\usepackage{placeins}
\usepackage{xcolor}

\IfFileExists{newtxtext.sty}{}{\usepackage{mathptmx}}

\allowdisplaybreaks
\numberwithin{equation}{section}
\newcommand{\iu}{\mathrm{i}}
\newcommand{\dd}{\mathrm{d}}
\newcommand{\RR}{\mathbb{R}}
\newcommand{\UU}{\bm{U}}
\newcommand{\kk}{\bm{k}}
\newcommand{\xx}{\bm{x}}
\newcommand{\velvec}{\bm{v}}
\newcommand{\PP}{\bm{P}}
\newcommand{\HH}{\bm{H}}
\newcommand{\VV}{\bm{V}}

\newcommand{\II}{\bm{I}}
\newcommand{\TT}{\mathsf{T}}

\DeclareMathOperator{\rank}{rank}
\DeclareMathOperator{\diag}{diag}
\DeclareMathOperator{\Null}{Null}

\lefttitle{P. Zhu, et al.}
\righttitle{Journal of Fluid Mechanics}

\title{Recovering Hidden Velocity and Vorticity from Thermal Measurements through Hydrodynamic Coupling}

\author{Pengfei Zhu\aff{1}, Wenjie Liu\aff{2},  \and  Leiming Du\aff{3,4}}

\affiliation{\aff{1}Bundesanstalt für Materialforschung und -prüfung (BAM), Unter den Eichen 87, Berlin, 12205, Germany
\aff{2}Department of Chemical Engineering, Universit\'e Laval, Quebec, G1V 0A6, Canada
\aff{3}Max Planck Institute for Sustainable Materials, Max-Planck-Straße 1, Düsseldorf, 40237, Germany
\aff{4}Department of Microelectronics, Delft University of Technology, Mekelweg 4, Delft, 2628 CD, Netherlands}

\corresau{Pengfei Zhu, \email{pengfei.zhu.1@ulaval.ca}}

\makeatletter
\def\ps@headings{%
  \let\@mkboth\markboth
  \def\@oddhead{\hfill\itshape\@righttitle\hfill}%
  \def\@evenhead{\hfill\itshape\@lefttitle\hfill}%
  \def\@oddfoot{\hfill\thepage\hfill}%
  \let\@evenfoot\@oddfoot
  \def\sectionmark##1{\markboth{##1}{}}%
  \def\subsectionmark##1{\markright{##1}}}
\def\ps@titlepage{%
  \let\@mkboth\@gobbletwo
  \let\@oddhead\@empty\let\@evenhead\@empty
  \def\@oddfoot{\hfill\thepage\hfill}\let\@evenfoot\@oddfoot}
\def\@maketitle{%
  \newpage\vspace*{8pt}%
  {\raggedright
   {\titlefont\@title\par}\vspace{16pt}%
   {\normalfont\authorfont\bfseries\@author\par}\vspace{5pt}%
   {\normalfont\small\@affiliation\par}\vspace{4pt}%
   \ifx\@corresau\empty\else{\normalfont\small\@corresau\par}\fi}}
\makeatother
\renewcommand{\email}[1]{\href{mailto:#1}{#1}}
\righttitle{Thermal recovery of hidden fluid motion}
\hypersetup{pdftitle={Recovering Hidden Velocity and Vorticity from Thermal Measurements through Hydrodynamic Coupling},pdfauthor={Pengfei Zhu and coauthors}}

\newcounter{suppfigure}



\begin{document}
\maketitle

\begin{abstract}
Temperature observations encode fluid motion through the advection of thermal gradients, but the resulting velocity information depends on both flow dynamics and measurement geometry. We establish this dependence by connecting hydrodynamic mode structure, noise-weighted observability and velocity--vorticity reconstruction. A homogeneous thermoviscous reference model identifies the transverse shear null space. In an incompressible constant-gradient reduction, an explicit transfer kernel gives the recoverable shear amplitude and the information lost to an unknown initial temperature. A single gradient measures one transverse combination; multiple configurations resolve both polarisations when their projections span the wavevector-normal plane. Nonlinear Taylor--Green evolution opens an initially silent thermal pathway through pressure-induced vertical acceleration, producing a temperature response quadratic in time. Plane Couette calculations show that the acquisition horizon maximising information per unit time precedes the kinetic-energy optimum, including when both are evaluated on the same initial-state subspace. On the main reference grid, thermal-only nonlinear inversions with matched data and noise budgets reduce the final Taylor--Green full-field velocity error from 5.455\% with repeated gradients to 1.69\% with independent gradients; corresponding vorticity errors decrease from 11.40\% to 3.41\%. Short probes of developed channel states at $Re_\tau=180$ show conditional phase-sensitive recovery within the measurement band, with unresolved high-Prandtl-number ($Pr$) scalar gradients. Finally, nuisance-profiled information and noisy nonlinear inversions connect the weak-coupling quadratic information law to a finite-noise recovery boundary. These results identify gradient orientation, dynamical transfer and sensor bandwidth as coupled controls of thermal flow reconstruction. Hydrodynamic amplification and thermal observability are distinguished explicitly, while nonlinear reconstruction remains conditional on the stated prior and shared-state assumptions.
\end{abstract}


\clearpage

\section{Introduction}\label{sec:introduction}
Velocity and vorticity determine coherent motion, shear-layer development, momentum transport and mixing in fluid flows~\citep{Robinson1991,Caulfield2021,BaileyStoll2016}. Established techniques, including particle image velocimetry~\citep{Westerweel2013}, particle tracking velocimetry~\citep{Maas1993} and laser Doppler velocimetry~\citep{George1973}, provide quantitative access to these fields. Direct measurements nevertheless remain difficult in confined geometries, near interfaces and where optical access or tracer deployment is restricted. Particle--interface interactions can themselves involve complex flow dynamics~\citep{Xie2025}. These considerations motivate inference from other measurable fields, provided that the physical link to velocity is sufficiently informative.

Temperature provides such a link through advection. Chaotic transport and passive-scalar mixing establish how scalar structures respond to fluid deformation and diffusion~\citep{Mokrani1997,Warhaft2000}; related questions of initial spectral content arise in mixing flows~\citep{Zhao2026}. The forward relation alone does not determine a unique inverse velocity field. Scalar distributions constrain motion across their contours, whereas motion tangent to those contours can remain undetected. This ambiguity underlies the analytical two-dimensional reconstruction of \citet{Sharma2019}, which combines an observed diffusive scalar with velocity information on a transverse curve. Physics-informed reconstruction has also recovered velocity and pressure from advected concentration images~\citep{Raissi2020}. These precedents make it essential to distinguish a new physical recovery criterion from another algorithm for fitting scalar observations.

Existing studies address several distinct parts of the problem. Thermal imaging has been used to reconstruct two-dimensional velocity fields~\citep{Tesch2022}; particle-carried scalar spectra~\citep{Saito2024} and schlieren-based density reconstruction~\citep{Long2025} concern related forward or diagnostic problems. Physics-informed formulations have been developed for passive-scalar emission and transport~\citep{Rawden2026} and for Reynolds-averaged flow reconstruction from boundary data~\citep{Zhang2026}. Their observation models and unknowns differ from thermal-only velocity inference. Physics-informed wave modelling in other sensing settings~\citep{Zhu2026JAP,Zhu2026THzPINNs} likewise illustrates the incorporation of governing equations without establishing fluid identifiability. A reconstruction that satisfies those equations can still be weakly constrained in velocity directions that produce little change in the observed scalar.

Variational data assimilation and inverse Navier--Stokes methods combine observations with dynamical constraints~\citep{Wang2023,Inubushi2026,Kontogiannis2022}. Related work on coherent turbulent motion, generative flow priors and conditional reconstruction highlights the roles of reduced descriptions and prior information~\citep{Massaro2026,Wang2026PRF,Parikh2026}. The question addressed here is the information supplied by the thermal measurements themselves: which velocity directions they distinguish, how that information develops in time, and whether it supports recovery at a specified noise level. This distinction is especially relevant for vorticity, whose dependence on velocity gradients increases sensitivity to unresolved scales.

Observability supplies a natural framework for this question. Finite-dimensional rank conditions identify invisible initial states, while weighted sensitivity operators quantify how noise affects their recovery. Broader issues of learning and stability in dynamical systems~\citep{Berry2025,Mironchenko2020}, and information-based descriptions of inverse problems~\citep{Konig2026,Ensslin2009}, provide complementary perspectives. In fluid mechanics, sparse sensing and state estimation connect the available measurements to particular dynamical structures~\citep{Mi2026,Lu2026,Manohar2022}. Thermal sensitivity additionally depends on the imposed gradient and thermal transport. Work on viscous heat equations, diffusive spectral matching and exceptional thermal dynamics~\citep{Simoncelli2020,Zhu2026Snell,Zhu2026Exceptional} concerns the transport operator; the velocity information carried by its measured output must be assessed separately.

Longitudinal and transverse decompositions provide a controlled reference for this assessment~\citep{Mao2020}. Thermoviscous stability in nonuniform flows~\citep{Hindmarsh2004}, collective liquid modes~\citep{Trachenko2016} and vortical--acoustic interaction~\citep{Wu2009} illustrate related coupling mechanisms in different physical settings. Here, homogeneous linear thermoviscous dynamics first isolates shear disturbances with no temperature signature. A separate incompressible, non-buoyant model then introduces a prescribed thermal gradient, whose advection makes selected velocity projections observable. The distinction between these backgrounds is retained throughout.

We connect this mechanism to an explicit modal inverse, a nuisance-adjusted information matrix and a reconstruction constrained by the fluid equations. The main physical issue is whether gradient geometry and dynamical evolution supply independent thermal signatures, rather than whether an optimisation algorithm can match a temperature record. Sections~\ref{sec:theory}--\ref{sec:coupling} establish the modal structure and gradient-dependent recovery conditions. Sections~\ref{sec:reconstruction} and~\ref{sec:general} relate these conditions to velocity and vorticity inference in nonuniform flows. Section~\ref{sec:discussion} tests the resulting distinctions using nonlinear vortex evolution, broadband Stokes inversions, non-normal Couette dynamics and finite-time channel probes. Section~\ref{sec:verification} examines the numerical and statistical evidence supporting each result.

The physical distinction emphasised here is between hydrodynamic amplification and thermal observability. Non-normal dynamics can produce strong kinetic growth in a modally stable flow \citep{Schmid2007}, whereas the information in a measurement depends on the disturbance-to-sensor map and its noise weighting \citep{WangWall2022}. Our Couette calculation isolates this distinction: wall-normal velocity drives lift-up and scalar encoding through parallel operator blocks. Removing the lift-up block changes energy gain substantially but leaves the temperature map unchanged. The difference between two optimising times is therefore interpreted as an objective-dependent acquisition result; the stronger mechanistic evidence is the invariant thermal map and the exact unobserved Squire subspace.

The other benchmarks retain complementary roles. The thermoviscous and modal analyses identify reference null directions and gradient geometry; the nonlinear calculations test conditional recovery; and the channel and finite-noise examples identify bandwidth and modelling limits. Temperature-observation-only refers to the measured channel, not to thermal feedback on the flow. Multiple-gradient records require a shared velocity realisation, and a small total-flow error is not automatically a small error in the unknown perturbation. 

\begin{figure}[htbp]\centering
\includegraphics[width=.98\linewidth]{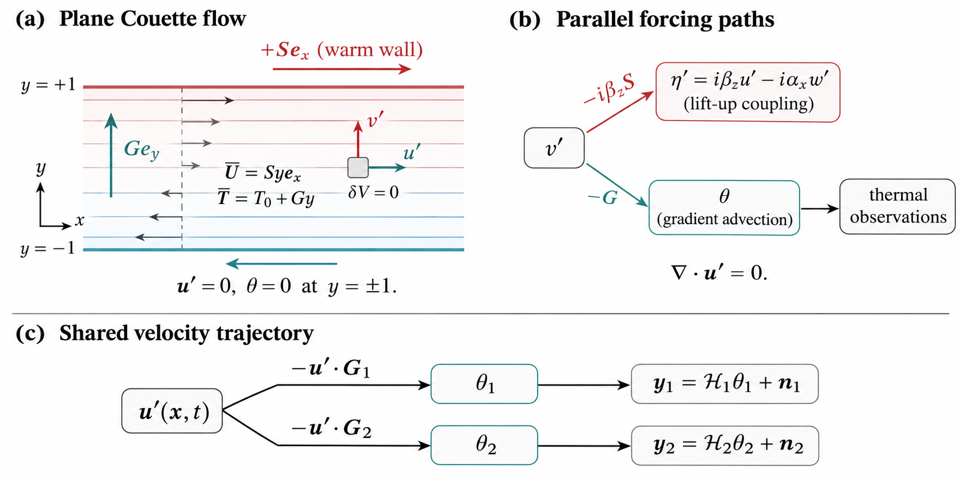}
\caption{Physical mechanisms of hydrodynamic coupling and thermal
	observation.
	(a) Plane Couette flow between two oppositely moving isothermal
	walls, with a steady base velocity
	$\overline{\boldsymbol{U}}=Sy\boldsymbol{e}_x$
	and an imposed background temperature
	$\overline{T}=T_0+Gy$.
	The velocity disturbance
	$\boldsymbol{u}'=(u',v',w')^{\mathrm{T}}$
	satisfies $\nabla\cdot\boldsymbol{u}'=0$.
	Wall-normal motion advects the background temperature gradient,
	whereas streamwise motion is directly thermally inactive
	for the prescribed wall-normal gradient.
	(b) Parallel coupling pathways in the linearised
	Orr--Sommerfeld--Squire and passive-temperature system.
	The wall-normal velocity disturbance $v'$ drives the
	wall-normal vorticity disturbance
	$\eta'=\mathrm{i}\beta_z u'-\mathrm{i}\alpha_x w'$
	through the lift-up coupling $-\mathrm{i}\beta_z S$,
	and the temperature disturbance $\theta$ through
	the gradient-advection coupling $-G$.
	The latter mechanism does not involve volumetric compression
	or expansion.
	Removing the lift-up coupling modifies kinetic-energy
	amplification without altering the thermal observation map.
	(c) Numerical acquisition using two distinguishable passive
	scalar fields with prescribed background gradients
	$\boldsymbol{G}_1$ and $\boldsymbol{G}_2$, evolved along
	a common velocity trajectory.
	The corresponding observations are obtained through
	measurement operators $\mathcal{H}_1$ and $\mathcal{H}_2$.
	Experimental implementation requires reproducible velocity
	realisations or independently distinguishable passive probes.}\label{fig:setup}
\end{figure}

Figure~\ref{fig:setup} makes these assumptions and paths explicit. Its Couette schematic separates the $v\to\eta$ lift-up branch from the $v\to\theta$ observation branch, while its scalar-copy diagram shows the shared velocity realisation required by the numerical gradient comparison. This distinction connects the interpretation of amplification to the practical acquisition assumptions developed in Section~\ref{sec:reconstruction}.

\section{Fluid dynamics and hidden hydrodynamic modes}\label{sec:theory}

\subsection{Conservation laws and thermoviscous state variables}\label{sec:governing}

Consider an unbounded or spatially periodic, isotropic Newtonian ideal
gas at equilibrium $(\rho_0,p_0,T_0,\velvec_0=\bm0)$. Assume constant
transport coefficients, small perturbations, no body force, Fourier heat
conduction, and negligible second-order viscous heating. Let $\eta>0$
be the dynamic shear viscosity, $\zeta\geq0$ the bulk viscosity,
$\kappa>0$ the thermal conductivity, and $c_v,c_p>0$ the specific
heats per unit mass. The linearised thermoviscous conservation equations are \citep{Boon1980}
\begin{subequations}\label{eq:linearised_physical}
	\begin{align}
		\partial_t\delta\rho+\rho_0\nabla\!\cdot\delta\velvec&=0,
		\label{eq:mass}\\
		\rho_0\partial_t\delta\velvec
		&=-\nabla\delta p+\eta\nabla^2\delta\velvec
		+\left(\zeta+\frac{\eta}{3}\right)
		\nabla(\nabla\!\cdot\delta\velvec),\label{eq:momentum}\\
		\rho_0c_v\partial_t\delta T
		&=-p_0\nabla\!\cdot\delta\velvec+\kappa\nabla^2\delta T.
		\label{eq:temperature}
	\end{align}
\end{subequations}
For an ideal gas, the linearised equation of state reads
\begin{equation}
	\delta p=\frac{p_0}{\rho_0}\delta\rho
	+\frac{p_0}{T_0}\delta T.
	\label{eq:EOS}
\end{equation}
Consequently, $(\delta\rho,\delta T,\delta\velvec)$ supply five independent
scalar state variables in three spatial dimensions; adding $\delta p$
as a sixth independent variable would double count the thermodynamic
constraint. We introduce the dimensionless perturbations
\begin{equation}
	r=\frac{\delta\rho}{\rho_0},\qquad
	\vartheta=\frac{\delta T}{T_0},\qquad
	b=\frac{p_0}{\rho_0},\qquad
	\gamma=\frac{c_p}{c_v}>1,
	\label{eq:dimensionless}
\end{equation}
and the transport coefficients
\begin{equation}
	\nu=\frac{\eta}{\rho_0},\qquad
	\nu_L=\frac{\zeta+4\eta/3}{\rho_0},\qquad
	\chi=\frac{\kappa}{\rho_0c_v},\qquad
	D_T=\frac{\kappa}{\rho_0c_p}=\frac{\chi}{\gamma}.
	\label{eq:transport}
\end{equation}
The adiabatic sound speed and the useful abbreviation $b$ satisfy
$c_s^2=\gamma b=\gamma p_0/\rho_0$. In terms of these variables,
Equations~\eqref{eq:linearised_physical}--\eqref{eq:EOS} reduce to
\begin{subequations}\label{eq:reduced_pde}
	\begin{align}
		\partial_t r&=-\nabla\!\cdot\velvec,\\
		\partial_t\velvec&=-b\nabla(r+\vartheta)+\nu\nabla^2\velvec
		+ (\nu_L-\nu)\nabla(\nabla\!\cdot\velvec),\\
		\partial_t\vartheta&=-(\gamma-1)\nabla\!\cdot\velvec
		+\chi\nabla^2\vartheta.
	\end{align}
\end{subequations}
This system accounts for compressional coupling, acoustic propagation,
heat diffusion and viscous attenuation, providing a controlled baseline for determining which fluid degrees of freedom
can be recovered from restricted observations.
Thermoviscous acoustic, entropy and vorticity decompositions are
consequences of equations~\eqref{eq:reduced_pde}--\eqref{eq:hydromodes}; the novel question considered below is how coupling and observation geometry
change the identifiability of these modes.
Physically, the homogeneous temperature equation responds to compression through $\nabla\!\cdot\bm u$. A transverse disturbance instead deforms the fluid without first-order volume change, so its viscous decay produces no linear temperature response in this model. The absence of a thermal signature therefore follows from the mechanical character of shear motion, even when its vorticity is nonzero.

\subsection{\texorpdfstring{Exact longitudinal--transverse spectral decomposition}{Exact longitudinal-transverse spectral decomposition}}\label{sec:modal}

We use the spatial Fourier transform
\begin{equation}
	\widehat{f}(\kk)=\int_{\RR^3}f(\xx)
	e^{-\iu\kk\cdot\xx}\,\dd\xx,
	\qquad k=|\kk|>0,\quad \bm e_k=\frac{\kk}{k}.
	\label{eq:FT}
\end{equation}
Following the hydrodynamic mode decomposition of \citet{Boon1980}, resolve the velocity parallel and perpendicular to the wavevector,
$\widehat\velvec=w\bm e_k+\widehat\velvec_\perp$, where
$w=\bm e_k\cdot\widehat\velvec$ and
$\bm e_k\cdot\widehat\velvec_\perp=0$. The longitudinal state
$\widehat{\bm z}=(\widehat r,w,\widehat\vartheta)^{\TT}$ evolves according
to
\begin{equation}
	\partial_t\widehat{\bm z}
	=\bm L_{\parallel}(k)\widehat{\bm z},\qquad
	\bm L_{\parallel}(k)=
	\begin{pmatrix}
		0 &-\iu k&0\\
		-\iu kb&-\nu_Lk^2&-\iu kb\\
		0&-\iu k(\gamma-1)&-\chi k^2
	\end{pmatrix}.
	\label{eq:Lparallel}
\end{equation}
The transverse part satisfies
\begin{equation}
	\partial_t\widehat\velvec_\perp=-\nu k^2\widehat\velvec_\perp.
	\label{eq:shear_exact}
\end{equation}
Hence the two shear eigenvalues, corresponding to two independent
polarisations in three dimensions, are exactly
\begin{equation}
	\lambda_{s,1}(k)=\lambda_{s,2}(k)=-\nu k^2.
	\label{eq:shear_lambda}
\end{equation}

The remaining three branches are longitudinal. In the hydrodynamic limit they consist of two damped sound modes and one thermal--entropy mode \citep{Boon1980}:
\begin{subequations}\label{eq:hydromodes}
	\begin{align}
		\lambda_\pm(k)&=\pm\iu c_sk-\Gamma k^2+O(k^3),
		\label{eq:sound_asymp}\\
		\lambda_h(k)&=-D_Tk^2+O(k^4),
		\label{eq:heat_asymp}\\
		\Gamma&=\frac12\left[\nu_L+(\gamma-1)D_T\right].
		\label{eq:Gamma}
	\end{align}
\end{subequations}
These expansions require $\nu_Lk/c_s\ll1$ and $\chi k/c_s\ll1$. The characteristic polynomial, attenuation calculation and exact spectral construction are collected in Appendix~\ref{app:dispersion}. The transverse null-space result above does not require the small-$k$ approximation.

For compactness we henceforth collect the three longitudinal
amplitudes and the two transverse velocity amplitudes into
$\widehat{\bm a}=(a_+,a_-,a_h,a_{s,1},a_{s,2})^{\TT}$. In a chosen
polarisation basis, this is related to the five independent physical
variables by an invertible, generally wave-vector-dependent matrix
$\VV(\kk)$ wherever the modal decomposition is regular.

\section{Thermal measurements and the baseline reconstruction constraint}\label{sec:observability}
\subsection{Measurement operator and the homogeneous reference case}\label{sec:identifiability}
For each nonzero Fourier wave vector, let the linearised state satisfy
$\partial_t\widehat\UU=\bm L(\kk)\widehat\UU$ and let an instrument
measure
\begin{equation}
	\widehat{\bm y}(\kk,t)=\HH(\kk)\widehat\UU(\kk,t)
	+\widehat{\bm n}(\kk,t),\label{eq:measurement}
\end{equation}
where $\HH$ is the observation operator and $\bm n$ denotes measurement
noise. Superscripts $*$ and $\TT$ denote the Hermitian adjoint and ordinary transpose, respectively. With samples at $t_1,\dots,t_N$ and modal state
$\widehat{\bm a}_0=\VV^{-1}\widehat\UU_0$, the data obey
\begin{equation}
	\bm y_N=\bm M_N(\kk)\widehat{\bm a}_0+\bm n_N,\quad
    \bm M_N(\kk)=\begin{pmatrix}
    	\HH\VV\diag(e^{\lambda_jt_1})\\
    	\vdots\\\HH\VV\diag(e^{\lambda_jt_N})
    \end{pmatrix}.
	\label{eq:sampled_observability}
\end{equation}
The five modal amplitudes can be uniquely determined in this
finite-dimensional noise-free model only if the sampled observability matrix has full column rank \citep{Kalman1963}:
\begin{equation}
	\rank\bm M_N(\kk)=5.\label{eq:rank_condition}
\end{equation}
For pure temperature observation, $\HH_T\widehat\UU=T_0\widehat\vartheta$.
A transverse initial state has
\begin{equation}
	\widehat r(0)=\widehat\vartheta(0)=w(0)=0,\quad
	\widehat\velvec_\perp(0)\ne\bm0,\label{eq:counterexample_init}
\end{equation}
and the exact homogeneous solution is
\begin{equation}
	\widehat\vartheta(\kk,t)=0,\qquad
	\widehat\velvec_\perp(\kk,t)=e^{-\nu k^2t}\widehat\velvec_\perp(\kk,0).
	\label{eq:counterexample_result}
\end{equation}
Thus, for each $\kk\ne0$, the two-dimensional transverse shear
subspace is contained in the temperature-observation null space of this baseline configuration.

\subsection{Recoverable target subspaces and noise-aware sensitivity}
Following the finite-dimensional observability criterion of \citet{Kalman1963}, we weight the output by its noise level. For a continuous-time observation with a positive-definite channel
noise weight $\bm R$, define
\begin{equation}
	\bm W_o(T)=\int_0^T e^{\bm L^*t}\HH^*\bm R^{-1}
	\HH e^{\bm L t}\,\dd t.\label{eq:gramian}
\end{equation}
Then $\Null\bm W_o(T)$ is precisely the unobservable initial-state
subspace of the finite-dimensional linear model. A positive-definite
Gramian establishes uniqueness, whereas its smallest eigenvalue
quantifies a worst-case noise sensitivity after state coordinates and
measurement units have been fixed. For a target parameter $\bm\xi$,
for real state coordinates and additive Gaussian noise with parameter-independent covariance, the local Fisher information is \citep{Kay1993}
\begin{equation}
	\bm F(\bm\xi)=\bm J^*\bm\Sigma^{-1}\bm J,\qquad
	\bm J=\frac{\partial\bm y_N}{\partial\bm\xi},
	\label{eq:Fisher}
\end{equation}
where $\bm\Sigma$ is the discrete covariance. For complex Fourier modes we apply the statistical formula to stacked real and imaginary parts, retaining only independent Fourier coefficients. Equation~\eqref{eq:gramian} corresponds to continuous white noise with intensity $\bm R$, equivalently an observation increment $\dd\bm Y=\HH\widehat\UU\,\dd t+\bm R^{1/2}\dd\bm B_t$, where $\bm B_t$ is standard Brownian motion. 

\section{Thermally encoded shear dynamics and explicit modal recovery}
\label{sec:coupling}
\subsection{Physical mechanism: advection of a background gradient}
Consider an incompressible, non-buoyant, constant-property local
model with a prescribed steady thermal background $\overline T(\xx)$.
The background temperature is maintained by boundary conditions or
external heating, and its influence on viscosity and density is
neglected. Linearising the temperature equation about zero base
velocity yields
\begin{equation}
	\partial_t\theta=\alpha\nabla^2\theta
	-\bm u\cdot\nabla\overline T,
	\qquad \nabla\cdot\bm u=0,
	\label{eq:gradient_temp}
\end{equation}
where $\theta$ is a dimensional temperature perturbation and
$\alpha$ denotes thermal diffusivity. For a constant-property fluid, $\alpha=\kappa/(\rho_0c_p)$. It equals $D_T$ of the thermodynamic benchmark when material parameters coincide. The velocity perturbation
satisfies the corresponding unforced, linear viscous equation projected
onto divergence-free fields,
\begin{equation}
	\partial_t\bm u=-\rho_0^{-1}\nabla\pi+\nu\nabla^2\bm u,
	\qquad \nabla\cdot\bm u=0.
	\label{eq:gradient_shear}
\end{equation}
This passive-scalar model has prescribed mechanical properties and excludes buoyancy. It is a separate background problem from the compressible ideal-gas benchmark in Section~\ref{sec:theory}. The distinction permits thermal gradients without inconsistent equilibrium density or pressure assumptions.
For an initially unperturbed scalar, the short-time, weak-diffusion interpretation is $\theta\simeq-\bm G\cdot\bm\xi$, where $\bm\xi$ is the fluid-parcel displacement. A parcel moving towards a warmer part of the background is colder than its new surroundings and creates a negative perturbation. Motion along an isotherm gives no such first-order contrast. The gradient thus converts displacement across isotherms into a measurable temperature difference.

The appearance of $c_v$ in equation~\eqref{eq:temperature} and $c_p$ in the passive thermal diffusivity is intentional. The former is the compressible internal-energy balance, including compression work. In the coupled ideal-gas eigenproblem, pressure relaxation gives the entropy diffusivity $D_T=\chi/\gamma=\kappa/(\rho_0c_p)$, with $\chi=\kappa/(\rho_0c_v)$. Here the constant-pressure passive-temperature model takes $\alpha$ as a prescribed material diffusivity. Equality of the numerical diffusivities does not identify the two governing models.

For a constant local gradient $\bm G=\nabla\overline T$ and one
Fourier shear polarisation $\bm e\perp\kk$, write
$\widehat{\bm u}=\bm e\,s$. The two amplitudes then satisfy
\begin{equation}
	\frac{\dd}{\dd t}\begin{pmatrix}h\\s\end{pmatrix}
	=\bm A_g
	\begin{pmatrix}h\\s\end{pmatrix},\qquad
	\bm A_g=\begin{pmatrix}-a&g\\0&-b_s\end{pmatrix},
	\label{eq:twomode}
\end{equation}
where $h=\widehat\theta$, $a=\alpha k^2$,
$b_s=\nu k^2$ and $g=-\bm G\cdot\bm e$.
The coupling $g$ is the projection of the imposed gradient onto the shear polarisation. In dimensional variables it has units of temperature per length, so that $gs$ is a temperature rate. A constant gradient can be imposed on an unbounded affine background, or through an affine-periodic temperature field whose perturbation is periodic.
For general spatially varying $\bm G$, its Fourier transform mixes
wave vectors, and Equation~\eqref{eq:twomode} becomes a local or Galerkin
reduction rather than an exact globally diagonal Fourier system.

\subsection{Thermal time signatures and an exact modal inverse}

The analytical solution of equation~\eqref{eq:twomode} for the thermal
output $y(t)=h(t)$ is
\begin{equation}
	y(t)=h(t)=e^{-at}h_0+g f_{a,b_s}(t)s_0,
	\qquad
	f_{a,b_s}(t)=
	\begin{cases}
		\dfrac{e^{-b_st}-e^{-at}}{a-b_s},
		& a\neq b_s,\\[6pt]
		te^{-at}, & a=b_s.
	\end{cases}
	\label{eq:twomode_response}
\end{equation}
Here, $h_0=h(0)$ and $s_0=s(0)$ denote the initial
temperature perturbation amplitude and the initial shear
velocity amplitude, respectively. The kernel can also be
expressed in the integral form
\begin{equation*}
	f_{a,b_s}(t)
	=\int_0^t e^{-a(t-\tau)}e^{-b_s\tau}
	\,\mathrm{d}\tau.
\end{equation*}
The factor $e^{-b_s\tau}$ describes the viscous decay of
the shear disturbance prior to thermal encoding, whereas
$e^{-a(t-\tau)}$ accounts for the subsequent thermal
diffusion between the forcing time $\tau$ and the
observation time $t$. The kernel thus represents the
accumulated thermal signature of the evolving shear
disturbance. The competition between viscous and thermal
diffusion determines the persistence of this signature,
with the equal-rate limit yielding the regular response
$te^{-at}$.

The sign follows directly from integrating the upper triangular
system. The Kalman observability test \citep{Kalman1963} uses the matrix

\begin{equation}
	\bm{\mathcal O}_2=
	\begin{pmatrix}1&0\\-a&g\end{pmatrix},\qquad
	\det\bm{\mathcal O}_2=g.\label{eq:kalman_coupling}
\end{equation}
Consequently, both $h_0$ and $s_0$ can be recovered from an ideal
continuous thermal signal if and only if $g\ne0$. Different decay rates
$a$ and $b_s$ are \emph{not} required: the equal-rate case yields the
linearly independent time signatures $e^{-at}$ and $te^{-at}$.
This result is local to the two-mode model and does not assert that a
single thermal channel recovers all five thermoviscous modes.

For measurements at $t_1\ne t_2$, the $2\times2$ matrix of temporal
signatures has determinant
\begin{equation}
	\det\bm M_2=g\big[e^{-at_1}f_{a,b_s}(t_2)
	-e^{-at_2}f_{a,b_s}(t_1)\big].\label{eq:two_samples}
\end{equation}
For $t_1,t_2\ge0$ distinct, this determinant is nonzero when $g\ne0$.
Therefore two ideal samples suffice for algebraic uniqueness in this
reduced case. Small time separations and large decay, however, can make
the determinant numerically tiny.

For example, if the initial thermal amplitude $h_0$ is known and $f_{a,b_s}(t)\ne0$, the recovered shear amplitude is explicitly
\begin{equation}
	\widehat{s}_0(t)=\frac{y(t)-e^{-at}h_0}{g f_{a,b_s}(t)}.
	\label{eq:single_shear_inverse}
\end{equation}
If $h_0$ is unknown, two or more measurements are jointly fitted to both temporal signatures. Equation~\eqref{eq:single_shear_inverse} is an idealised inverse, not a noise-robust prescription (dividing by a small response requires temporal weighting and regularisation). The recovered modal history is $\widehat{s}(t)=e^{-b_st}\widehat{s}_0$, allowing transverse velocity and its vorticity contribution to be reconstructed as $\widehat{\bm u}_{\perp}=\bm e\widehat{s}$ and $\widehat{\bm\omega}_{\perp}=\iu\kk\times\bm e\widehat{s}$.

\subsection{Information strength: uniqueness is not stability}
Suppose the measured temperature has stationary white observation-noise
intensity $r_n>0$ in the idealised continuous-time model. Set
$u(t)=e^{-at}$ and $f(t)=f_{a,b_s}(t)$. Then
\begin{equation}
	\bm W_g(T)=\frac{1}{r_n}
	\begin{pmatrix}
		I_{uu}&g I_{uf}\\
		g I_{uf}&g^2 I_{ff}
	\end{pmatrix},\qquad
	I_{pq}=\int_0^T p(t)q(t)\,\dd t,
	\label{eq:gramian_two_mode}
\end{equation}
and its determinant is
\begin{equation}
	\det\bm W_g(T)=\frac{g^2}{r_n^2}
		\big(I_{uu}I_{ff}-I_{uf}^2\big).
	\label{eq:gramian_det}
\end{equation}
For $T>0$, $f$ and $u$ are linearly independent, so strict
Cauchy--Schwarz gives $I_{uu}I_{ff}-I_{uf}^2>0$.
For fixed $T,a,b_s,r_n$ with $g\to0$, the smaller eigenvalue is
\begin{equation}
	\lambda_{\min}(\bm W_g)=\frac{g^2}{r_n}
	\left(I_{ff}-\frac{I_{uf}^2}{I_{uu}}\right)
	+O(g^4),\label{eq:small_coupling}
\end{equation}
where the expansion assumes fixed physical state coordinates and units.
Hence the worst-direction standard-deviation bound grows as
$1/|g|$ in a noise-limited estimation problem. Arbitrarily weak
nonzero coupling restores formal uniqueness but not robust inference.
The coefficient also depends on decay rates, acquisition window,
noise level and the distinction between the two time signatures.

Eliminating the unknown initial thermal amplitude by a Schur complement gives the profiled shear information \citep{Kay1993,Golub1973},
\begin{equation}
\mathcal I_s(T)=\frac{g^2}{r_n}\left(I_{ff}-\frac{I_{uf}^2}{I_{uu}}\right).
\label{eq:profile_information}
\end{equation}
Unlike the smallest full-state Gramian eigenvalue, this quantity obeys an exact quadratic law in $g$ for the stated linear model. The subtraction removes the part of the shear signature that can be reproduced by changing $h_0$. For positive $a,b_s$, its short- and long-time limits are
\begin{equation}
\mathcal I_s(T)\sim\frac{g^2T^3}{12r_n}\quad(T\to0),\qquad
\mathcal I_s(\infty)=\frac{g^2}{2r_nb_s(a+b_s)^2}.
\label{eq:profile_limits}
\end{equation}
The short-time result follows by projecting $f(t)\simeq t$ off $u(t)\simeq1$, giving $\int_0^T(t-T/2)^2\,\dd t=T^3/12$. Diffusive decay produces the finite long-time information. At fixed modal noise and coupling, the latter scales as $k^{-6}$ because $a$ and $b_s$ both scale as $k^2$. This is a modal attenuation law, rather than a turbulent spectral scaling. Closed expressions for the required integrals are given in Appendix~\ref{app:information}.

\subsection{A three-dimensional geometric limit and how to lift it}
At a fixed $\kk\ne0$, choose orthonormal transverse polarisations
$\bm e_1,\bm e_2$. For temperature observation in a fixed, constant
background gradient, the Fourier dynamics have the structure
\begin{equation}
	\dot h=-ah+g_1s_1+g_2s_2,\qquad
	\dot s_1=-b_ss_1,\quad \dot s_2=-b_ss_2,
	\quad g_j=-\bm G\cdot\bm e_j.
	\label{eq:three_mode}
\end{equation}
Only the combination $g_1s_1+g_2s_2$ is visible, because the two
shear polarisations share the same decay rate. For
$(g_1,g_2)\ne(0,0)$, the orthogonal combination
$g_2s_1-g_1s_2$ is an exact thermal-observation null direction.
Increasing the number of time samples cannot lift this degeneracy.

If separate experiments can reproduce the same initial shear state
under gradient configurations $\bm G^{(1)},\dots,\bm G^{(m)}$, define
\begin{equation}
	\bm B_{qj}=-\bm G^{(q)}\cdot\bm e_j,
	\quad q=1,\dots,m,\ j=1,2.\label{eq:gradient_matrix}
\end{equation}
After accounting for the known thermal contribution in each experiment,
both shear amplitudes are structurally identifiable only if
\begin{equation}
	\rank\bm B=2.\label{eq:gradient_rank}
\end{equation}
This is an experimental-design condition, not an assertion that two
uncontrolled thermal image sequences automatically supply independent
information. It requires reproducible initial conditions, or a
joint model of the differing initial states. Alternatively, appropriately
oriented velocity measurements directly observe the missing component.

The relevant independence is that of the projections onto the plane normal to $\kk$, not that of the laboratory gradients alone. For two configurations and a right-handed basis $(\bm e_1,\bm e_2,\bm e_k)$,
\begin{equation}
\det\bm B=(\bm G^{(1)}\times\bm G^{(2)})\cdot\bm e_k.
\label{eq:projected_det}
\end{equation}
Thus two non-collinear gradients still leave a null direction when $\kk$ lies in their plane. A target containing such wavevectors requires another independent projection. Three gradients spanning $\RR^3$ remove this geometric obstruction at every nonzero wavevector in the constant-gradient model. Sensor bandwidth and thermal decay still govern conditioning. The spatially uniform velocity mode $k=0$ is outside this Fourier argument and requires a separate treatment of the mean temperature and boundary conditions.

\section{Reconstruction of velocity and vorticity from thermal data}
\label{sec:reconstruction}
\subsection{Multiple thermal configurations and transverse-mode inversion}
At fixed $\kk\ne\bm0$, represent the transverse velocity by two polarisations,
$\widehat{\bm u}_{\perp}=s_1\bm e_1+s_2\bm e_2$, with $\bm e_j\cdot\kk=0$. Suppose that $m$ experiments reproduce the same initial velocity state but impose separately calibrated, constant thermal gradients $\bm G^{(q)}$. Each experiment may have an unknown initial thermal amplitude $h_{q0}$, which must be fitted or independently calibrated. Define
\begin{equation}
	B_{qj}=-\bm G^{(q)}\cdot\bm e_j,\qquad
	\bm s_0=(s_{10},s_{20})^{\TT},\qquad
	f(t)=f_{a,b_s}(t).
	\label{eq:inverse_B}
\end{equation}
For equal thermal diffusivity and a common wave number in the reduced constant-gradient model, the measured Fourier coefficients satisfy
\begin{equation}
	y_q(t_\ell)=e^{-at_\ell}h_{q0}
	+f(t_\ell)\sum_{j=1}^2 B_{qj}s_{j0}+n_{q\ell}.
	\label{eq:multirun_forward}
\end{equation}
Stacking all observations yields a linear reconstruction model
\begin{equation}
	\bm y=\bm A_T\bm h_0+\bm K_s\bm s_0+\bm n
	=\bm M\bm\xi+\bm n,\qquad
	\bm\xi=(\bm h_0^{\TT},\bm s_0^{\TT})^{\TT},
	\label{eq:multi_inverse_model}
\end{equation}
where $[\bm A_T]_{(q\ell),r}=\delta_{qr}e^{-at_\ell}$ and
$[\bm K_s]_{(q\ell),j}=f(t_\ell)B_{qj}$.
A common but unknown initial shear state is crucial: for independent unknown states across experiments, different gradient orientations alone do not determine one common two-component velocity vector. When the noise covariance is $\bm\Sigma\succ0$, a quadratic regularised estimate is \citep{Stuart2010}
\begin{equation}
	\widehat{\bm\xi}=\arg\min_{\bm\xi}
		\left\|\bm\Sigma^{-1/2}(\bm M\bm\xi-\bm y)\right\|_2^2
		+\lambda\left\|\bm L_r(\bm\xi-\bm\xi_{\rm prior})\right\|_2^2.
	\label{eq:modal_Tikhonov}
\end{equation}
With a quadratic penalty the minimiser solves
\begin{equation}
	(\bm M^*\bm\Sigma^{-1}\bm M+\lambda\bm L_r^*\bm L_r)\widehat{\bm\xi}
	=\bm M^*\bm\Sigma^{-1}\bm y+\lambda\bm L_r^*\bm L_r\bm\xi_{\rm prior}.
	\label{eq:modal_normal}
\end{equation}
The shear reconstruction requires two independent transverse gradient projections, $\rank\bm B=2$, and temporal signatures that separate shear from unknown thermal initial conditions. More generally the exact criterion is the rank and conditioning of the nuisance-adjusted matrix. Eliminating the linear thermal amplitudes by weighted least squares projects the residual off their column space \citep{Golub1973}. For $\bm W=\bm\Sigma^{-1}$ define the weighted residual projector
\begin{equation}
	\bm P_T=\bm I-\bm A_T(\bm A_T^*\bm W\bm A_T)^{-1}\bm A_T^*\bm W,
	\qquad \bm F_s=\bm K_s^*\bm W\bm P_T\bm K_s,
	\label{eq:schur_shear}
\end{equation}
assuming $\bm A_T$ has full column rank. The matrix $\bm F_s$ is the Fisher information on shear after elimination of the nuisance thermal amplitudes. Its smallest eigenvalue measures the worst measured shear direction. Reconstruction at realistic noise levels, rather than formal rank alone, is the relevant performance criterion.

For continuous observations over a common window, with independent white noise of equal intensity and a separately fitted initial temperature in each run, the continuous counterpart of equation~\eqref{eq:schur_shear} factorises as
\begin{equation}
\bm F_s=c_T\bm B^{\TT}\bm B,\qquad
c_T=\frac{1}{r_n}\left(I_{ff}-\frac{I_{uf}^2}{I_{uu}}\right)>0.
\label{eq:geometry_information}
\end{equation}
With $\bm E_\perp=(\bm e_1,\bm e_2)$ and
$\bm C_G=\sum_q\bm G^{(q)}(\bm G^{(q)})^{\TT}$, one has
$\bm B^{\TT}\bm B=\bm E_\perp^{\TT}\bm C_G\bm E_\perp$.
This separates temporal distinguishability from directional coverage. Repeating a gradient increases the information on its measured projection but leaves its null direction intact. For three mutually orthogonal gradients of equal magnitude $G_0$, $\bm C_G=G_0^2\bm I$ and both transverse directions have information $c_TG_0^2$ at every nonzero wavevector. This comparison specifies the gradient budget; additional configurations also require additional data acquisition.

The modal estimates lead to physically interpretable fields via
\begin{equation}
	\widehat{\bm u}_{\perp}(\kk,t)=\sum_{j=1}^2\bm e_j(\kk)e^{-\nu k^2t}\widehat{s}_{j0}(\kk),\qquad
	\widehat{\bm\omega}_{\perp}(\kk,t)=\iu\kk\times\widehat{\bm u}_{\perp}(\kk,t).
	\label{eq:velocity_vorticity_recon}
\end{equation}
Inverse spatial Fourier transformation reconstructs the transverse velocity and vorticity over the resolved bandwidth. In this homogeneous reference model, the longitudinal velocity requires separate constraints or sensing; it is not silently supplied by the transverse reconstruction. Moreover, temperature information at a boundary must be linked to internal coefficients by the actual thermal boundary observation operator before Equation~\eqref{eq:multirun_forward} can be used.

The multiple-configuration inverse assumes more than repetition of the same operating condition. In the numerical comparisons, separate passive scalar equations are advanced on exactly one velocity trajectory. A reproducible laminar or phase-locked experiment might approximate sequential acquisition, provided repeatability and thermal feedback are measured. Turbulent repetitions generally share statistics rather than their instantaneous velocity field. Also, superposing two gradients in one fluid produces their vector sum, not two distinguishable temperature records. Simultaneous distinguishable passive tracers could share a trajectory, but require calibrated transport and observation models. Programmed heating within one record requires a new non-autonomous sensitivity analysis. Neither implementation is demonstrated by the present scalar-copy simulations.

Run-to-run velocity differences weaken the shared-state inverse; a local Gaussian mismatch model is given in Appendix~\ref{app:run_mismatch}. Pooling thermal records therefore requires either the same velocity realisation or a calibrated statistical relation between runs. Thermal passivity alone does not make unrelated turbulent realisations interchangeable.

\subsection{A local velocity-reconstruction identity for independent thermal probes}
For a known, steady incompressible base flow $\overline{\bm U}(\xx)$ and base thermal field $\overline T_q(\xx)$, linearization of passive-scalar transport about a consistent steady background gives
\begin{equation}
	\mathcal L_{T,q}\theta_q=-\bm u\cdot\nabla\overline T_q,
	\qquad \mathcal L_{T,q}=\partial_t+\overline{\bm U}\cdot\nabla-\alpha_q\nabla^2.
	\label{eq:linear_passive}
\end{equation}
The scalar transport equation constrains velocity along the scalar gradient, as in the planar reconstruction of \citet{Sharma2019}. For independently observed passive scalar fields or repeated experiments with a reproducible velocity perturbation, define $d_q=-\mathcal L_{T,q}\theta_q$ and stack the gradient rows into $\bm G_T$. Then
\begin{equation}
	\bm d(\xx,t)=\bm G_T(\xx)\bm u(\xx,t),\qquad
	[\bm G_T]_{q:}=(\nabla\overline T_q)^{\TT}.
	\label{eq:local_gradient_system}
\end{equation}
At locations where the three-dimensional gradient matrix has full column rank, an ideal local estimate is
\begin{equation}
	\widehat{\bm u}_{\rm loc}
	=(\bm G_T^{\TT}\bm W_T\bm G_T)^{-1}
	\bm G_T^{\TT}\bm W_T\bm d,
	\label{eq:local_velocity_formula}
\end{equation}
with positive-definite weighting $\bm W_T$. If there are exactly three independent gradients this reduces to $\widehat{\bm u}_{\rm loc}=\bm G_T^{-1}\bm d$. This identity is a constructive mechanism, not a claim that a single fluid simultaneously possesses multiple independently controllable temperature fields. It requires separately distinguishable scalar tracers or reproducible experiments, known base fields and access to the internal scalar derivatives. Its direct use with noisy images is fragile, because $\mathcal L_{T,q}$ differentiates data. Spatially unresolved velocity and unobserved temperature are addressed by the PDE-constrained formulation below.

\subsection{Reconstruction constrained by fluid dynamics in nonuniform base flows}
To move beyond the zero-velocity constant-gradient reduction, consider a steady divergence-free base flow $\overline{\bm U}(\xx)$ that satisfies the base momentum equations, and a compatible steady background scalar $\overline T(\xx)$ maintained by specified boundary values or sources. Neglecting buoyancy and property variations, first-order disturbances obey the linearised hydrodynamic and passive-scalar equations \citep{SchmidHenningson2001,Warhaft2000}
\begin{subequations}\label{eq:nonuniform_linearization}
	\begin{align}
		\partial_t\bm u+\overline{\bm U}\cdot\nabla\bm u
		+\bm u\cdot\nabla\overline{\bm U}
		&=-\rho_0^{-1}\nabla p'+\nu\nabla^2\bm u,\\
		\nabla\cdot\bm u&=0,\\
		\partial_t\theta+\overline{\bm U}\cdot\nabla\theta
		+\bm u\cdot\nabla\overline T&=\alpha\nabla^2\theta.
	\end{align}
\end{subequations}
The term $\bm u\cdot\nabla\overline{\bm U}$ captures linearised shear production and provides a natural route for dynamical redistribution of velocity information, while $\bm u\cdot\nabla\overline T$ supplies the observed thermal signature. The model remains linear in the disturbances despite the nonuniform base state.

Write the actual experimental data as
\begin{equation}
	\bm y_q(t)=\mathcal H_{T,q}\theta_q(t)+\bm n_q(t),
	\label{eq:physical_sensor}
\end{equation}
where $\mathcal H_{T,q}$ includes the spatial sampling, observed boundary or volume, temporal integration and instrument response. A reconstruction can estimate the initial perturbation velocity, pressure and compatible temperature state through the PDE evolution. Following the variational assimilation formulation of \citet{LeDimet1986}, with PDE sensitivities evaluated through adjoint methods \citep{GilesPierce2000}, we minimise the thermal misfit over dynamically admissible trajectories
\begin{equation}
			\min_{\{\bm u,\theta,p'\},\bm\xi_0}\quad
			\sum_q\left\|\bm\Sigma_q^{-1/2}(\mathcal H_{T,q}\theta_q-\bm y_q)\right\|_{\mathcal Y_q}^2
			+\lambda\mathcal R(\bm\xi_0,\bm u)
				\label{eq:PDE_inverse}
\end{equation}
subject to Equations~\eqref{eq:nonuniform_linearization}, specified boundary and initial conditions.

Pressure in this incompressible formulation enforces the divergence-free constraint. It is determined up to an additive gauge by the momentum equation and boundary conditions. It supplies no independent measurement. The objective in equation~\eqref{eq:PDE_inverse} selects among dynamically admissible initial states by balancing their thermal discrepancy against the prescribed regularisation.

For the nonlinear inversions below, the forward constraints retain the full advective terms. About a trial trajectory $(\bm u_*,\theta_{q,*})$ with constant imposed gradient $\bm G_q$, the tangent scalar equation is
\begin{equation}
(\partial_t+\bm u_*\cdot\nabla-\alpha_q\nabla^2)\delta\theta_q
=-\delta\bm u\cdot(\bm G_q+\nabla\theta_{q,*}).
\label{eq:nonlinear_tangent_scalar}
\end{equation}
Thus nonlinear evolution changes the thermal gradients sampled by a velocity perturbation. Its local sensitivity is obtained by evolving this equation together with the tangent momentum equations and applying the actual sensor operator. The associated Fisher matrix describes local distinguishability about that trajectory. Global uniqueness does not follow from a positive local matrix.
In material terms, the velocity gradient rotates and stretches the total scalar gradient, whereas diffusion smooths the resulting fine structure. A disturbance initially tangent to an isotherm can consequently acquire a thermal signature as the gradient and velocity evolve. This mechanism motivates evaluating sensitivity along the evolving trajectory rather than using the initial gradient orientation alone.

The distinction between data sensitivity and regularisation is also essential \citep{Stuart2010}. Let $\bm J_a$ differentiate the thermal record with respect to the inverse control. The statistical data information and the Gauss--Newton curvature of the averaged objective used in equation~\eqref{eq:nonlinear_cost} are
\begin{align}
\bm F_{\mathrm{data}}&=\bm J_a^*\bm\Sigma^{-1}\bm J_a,\\
\bm H_{\mathrm{GN}}^{(J)}&=\frac{\bm F_{\mathrm{data}}}{N_tN_rN_{\mathrm{pix}}}
+\beta_{\mathrm{reg}}\bm I.
\label{eq:data_prior}
\end{align}
Here $\bm\Sigma=\sigma_\theta^2\bm I$ for independent pixel noise. Both terms in the second line use the same objective scaling. Positive regularised curvature can result from the penalty even when the data information is singular. A full nonlinear Hessian can contain residual-weighted second derivatives as well. Consequently a successful regularised reconstruction does not establish full nonlinear observability. Removing the explicit penalty alone also leaves the smooth control map, incompressibility, dynamical constraints and finite optimisation budget. These influences require separate ablations.

The unknowns and admissible initial-state subspace must be declared for each experiment. If a single setup has insufficient information, data fitting and regularisation alone do not establish uniqueness. Multiple runs can be assimilated jointly only with a shared-state assumption or a justified state-transition model. Weak-constraint alternatives require calibrated model-error weights; the inversions below enforce the forward equations as strong constraints \citep{LeDimet1986}.

After solving, the vorticity and its perturbation equation are
\begin{equation}
	\bm\omega_{\rm rec}=\nabla\times\bm u_{\rm rec},\qquad
	\partial_t\bm\omega'=
	\nabla\times\big(\overline{\bm U}\times\bm\omega'
	+\bm u\times\overline{\bm\omega}\big)+\nu\nabla^2\bm\omega',
	\label{eq:vorticity_evolution}
\end{equation}
where $\overline{\bm\omega}=\nabla\times\overline{\bm U}$ and the vorticity equation assumes the stated incompressible, constant-viscosity linearization. This creates a stringent physical validation target: reconstruction should recover vortex geometry, circulation and temporal evolution (not only a scalar modal coefficient).

For a divergence-free velocity error $\bm e_u$ in a periodic domain, Parseval's identity gives
\begin{equation}
\|\bm e_\omega\|_{L^2}^2
=\sum_{\kk\ne0}k^2|\widehat{\bm e}_u(\kk)|^2,\qquad
\bm e_\omega=\nabla\times\bm e_u,
\label{eq:vorticity_error_weight}
\end{equation}
using Fourier coefficients normalised consistently with the spatial norm. The factor $k^2$ explains why a small velocity error can coexist with appreciable vorticity error. Spectral energy agreement is also insufficient to certify vortex location, because it omits Fourier phase. We therefore assess physical-space errors and vortex geometry alongside spectra in Section~\ref{sec:results_nonlinear}.

\subsection{Physical recovery scales and experiment design}
For a specified target velocity subspace $\bm\xi$, define the sensitivity of actual measurements by $\bm J(\bm q)=\partial\bm\mu(\bm q,\bm\xi)/\partial\bm\xi$, where $\bm q$ denotes admissible thermal-gradient configurations, acquisition times, and sensor locations. Its whitened singular values indicate which velocity combinations can be resolved in noise. An E-optimal design maximises the smallest target-information eigenvalue \citep{Pukelsheim2006}:
\begin{equation}
	\max_{\bm q\in\mathcal Q}\ \lambda_{\min}
	\big[\bm D^*\bm J(\bm q)^*\bm\Sigma(\bm q)^{-1}
	\bm J(\bm q)\bm D\big]
	\label{eq:design}
\end{equation}
subject to heat-input, flow disturbance, sampling and boundary constraints. The columns of $\bm D$ specify a normalised velocity target subspace; a full system-wide eigenvalue is not meaningful if unrequested states remain unobservable.

At larger wave number, the thermal and shear signatures are strongly damped through $a=\alpha k^2$ and $b_s=\nu k^2$. Thus a nominally identifiable small-scale vortex may be practically unrecoverable under finite sampling and noise. We define a recoverable wavenumber band $\mathcal K_{\rm rec}$ by a prescribed uncertainty or whitened singular-value threshold, with the threshold, units, and velocity normalisation explicitly stated. The band and the associated vorticity errors must be measured from the actual observation operator (rather than read off from the mere nonzero value of $\bm G\cdot\bm e$). Section~\ref{sec:results_channel} implements this distinction with phase-sensitive spectral errors, while Section~\ref{sec:results_limits} quantifies a noise-dependent target-amplitude boundary.

For example, with a Gaussian observation model, normalised target coordinates $\bm\xi$ and a locally unbiased estimator, the Cram\'er--Rao covariance bound is \citep{Kay1993}
\begin{equation}
\operatorname{Cov}(\widehat{\bm\xi})\succeq\bm F_{\rm prof}^{-1},
\label{eq:target_cramer_rao}
\end{equation}
on a full-rank target, where $\bm F_{\rm prof}$ profiles any fitted nuisance state. A conditional recovery band may then be defined by
\begin{equation}
\mathcal K_{\rm rec}=\{\kk:\lambda_{\min}[\bm F_{\rm prof}(\kk)]
\geq\delta_{\rm tol}^{-2}\},
\label{eq:recovery_band}
\end{equation}
where $\delta_{\rm tol}$ is the allowed standard deviation in those coordinates. This is a local information criterion. Bias from regularisation, restricted controls or model discrepancy must be assessed by actual inversions, as in Section~\ref{sec:results_limits}.

\section{Dynamical information transfer in shear and bounded flows}
\label{sec:general}
Intrinsic flow dynamics can transfer an initially hidden disturbance into the measured thermal sector. Appendix~\ref{app:block_transfer} gives the general block-system response and its finite-dimensional observability condition \citep{Kalman1963}.

The Couette example in Section~\ref{sec:results_couette} gives a particularly direct physical test. The two coloured arrows in Figure~\ref{fig:setup}(b) identify the nonzero off-diagonal forcing paths. Its state $(v,\eta,\theta)$ has a triangular structure,
\begin{equation}
\partial_t\begin{pmatrix}v\\\eta\\\theta\end{pmatrix}
=\begin{pmatrix}A_v&0&0\\C_L&A_\eta&0\\C_T&0&A_\theta\end{pmatrix}
\begin{pmatrix}v\\\eta\\\theta\end{pmatrix}.
\label{eq:parallel_paths}
\end{equation}
Changing only the lift-up block $C_L$ changes velocity amplification without changing the $(v,\theta)$ subsystem or its thermal observation map. Figure~\ref{fig9}(c) measures this separation. This ablation is an operator diagnostic (not another Navier--Stokes base flow). It does not imply that energy and information are unrelated in every flow: they still share the wall-normal dynamics, and other backgrounds may have feedback absent from this triangular system. It establishes why energetic growth alone is not a sufficient measure of thermal information.

\input{sections/07_results.tex}

\input{sections/08_verification.tex}

\section{Conclusions}\label{sec:conclusion}
Advection of a prescribed thermal background provides a controllable route by which velocity and vorticity can be inferred from temperature observations. Its effectiveness is determined jointly by gradient geometry, hydrodynamic evolution and the measurement operator. The homogeneous thermoviscous model isolates an exactly invisible transverse shear subspace. In the incompressible constant-gradient reduction, the transfer kernel identifies the measured shear projection and separates it from an unknown initial temperature. Multiple configurations recover both transverse amplitudes when their projections span the wavevector-normal plane. Two non-collinear laboratory gradients satisfy this condition only for wavevectors outside their common plane; three spanning gradients remove that geometric obstruction throughout the nonzero Fourier band.

The numerical results distinguish the creation of a thermal signature from recovery of the underlying flow. Nonlinear Taylor--Green evolution produces a vertical-gradient signal at second order in time through pressure-induced vertical acceleration, whereas the corresponding Stokes solution remains silent. This pressure-mediated redistribution of velocity is consistent with incompressibility and does not represent a pressure source of vorticity. In plane Couette flow, kinetic amplification and thermal observation follow parallel pathways. The horizon maximising weakest-direction information per unit time is approximately $10.57$, compared with energy-optimal horizons $20.31$ in the full velocity space and $19.28$ on the same prescribed target. Accumulated information remains non-decreasing; the finite acquisition optimum arises from the stated time cost.

Independent gradients improve actual reconstruction under matched data and noise budgets. In the broadband Stokes test, the initial-velocity error decreases from $71.11\%$ to $1.75\%$ on the identifiable target. In the nonlinear Taylor--Green inverse on the main reference grid, the final full-field velocity and vorticity errors decrease {from $5.455\%$ and $11.40\%$ to $1.69\%$ and $3.41\%$}, respectively, after an uncorrected forecast beyond the observation interval. Spatial error maps, vortex-mask overlap and phase-sensitive diagnostics support this structural recovery. The developed-channel probes at $Re_\tau=180$ similarly demonstrate improved recovery within the sensor band, while their spatial checks restrict interpretation of unresolved high-$Pr$ scalar gradients. These results concern the specified priors, observation operators and finite optimisation budgets. The independent-gradient initial error is $17.86\%$ when normalised by the unknown perturbation RMS. The full-field comparison uses one disturbance and one paired noise realisation, so recovery of resting-reference-hidden components does not by itself separate nonlinear data information from regularisation.

The noise-dependent boundary follows from the strength and independence of the measured signatures. Profiling the unknown initial temperature gives an exact quadratic coupling law for the reduced-model shear information, a $T^3$ short-time onset and a finite long-time limit. Nonlinear target inversions show that advection and model error can shift the practical recovery boundary even when the coupling remains nonzero. Vorticity imposes a further resolution requirement through the wave-number weighting of velocity error. Together, the analytical and numerical results provide a physical basis for designing thermal flow measurements: independent gradient projections determine directional coverage, dynamical transfer determines the informative time history, and sensor bandwidth and noise determine the scales that can be recovered.

Previous studies have demonstrated the feasibility of inferring fluid motion from advected scalar fields through analytical reconstruction, physics-informed inversion and thermal imaging \citep{Sharma2019,Raissi2020,Tesch2022}. However, successful reconstruction does not necessarily establish which velocity components are uniquely identifiable or robustly constrained by the measurements. The present study addresses this distinction by linking hydrodynamic mode coupling, thermal-gradient geometry and noise-dependent observability, thereby providing a physical criterion for measurement design rather than relying solely on reconstruction accuracy. Several limitations remain important for experimental implementation. Independent-gradient measurements require either reproducible flow realisations or simultaneously distinguishable passive-scalar probes, whereas arbitrary turbulent realisations cannot generally be combined under a shared-state assumption. Moreover, experimentally accessible surface temperatures do not directly provide the volumetric information assumed in the numerical benchmarks, and finite sensor resolution, thermal diffusion and measurement noise further restrict recoverable velocity and vorticity scales. Future experimental validation should therefore focus on controlled gradient configurations, realistic boundary observation operators and independently assessed flow repeatability. These considerations establish both the practical scope and the remaining challenges of thermal-only reconstruction in complex three-dimensional flows.

\begin{appen}
\renewcommand{\theHsection}{appendix.\Alph{section}}
\renewcommand{\theHequation}{\theHsection.\arabic{equation}}

\section{Longitudinal dispersion and spectral construction}\label{app:dispersion}
The longitudinal thermoviscous branches follow from the conservation laws in Section~\ref{sec:governing}, using the hydrodynamic decomposition of \citet{Boon1980}. Direct evaluation of $\det[\lambda\bm I-\bm L_\parallel(k)]$ gives the exact characteristic equation
\begin{equation}
\lambda^3+(\nu_L+\chi)k^2\lambda^2
+\left(c_s^2k^2+\nu_L\chi k^4\right)\lambda+b\chi k^4=0.
\label{eq:cubic}
\end{equation}
Writing $A=\nu_L+\chi$, $B=\nu_L\chi$ and $C=b\chi$ recovers the polynomial $p(\lambda,k)=\lambda^3+Ak^2\lambda^2+(c_s^2k^2+Bk^4)\lambda+Ck^4$. Setting $\lambda_h=-dk^2+O(k^4)$ gives $(-c_s^2d+C)k^4=0$, hence $d=C/c_s^2=\chi/\gamma=D_T$. For a sound branch $\lambda_s=s\iu c_sk+qk^2+O(k^3)$, $s=\pm1$, the order-$k^4$ balance is
\begin{equation}
-2c_s^2q-Ac_s^2+C=0,\qquad
q=-\frac12\left(A-\frac{C}{c_s^2}\right)
=-\frac12\left[\nu_L+(\gamma-1)D_T\right].
\label{eq:appendix_attenuation}
\end{equation}
This yields the attenuation coefficient in equation~\eqref{eq:Gamma}. We retain the convention $\widehat\UU(t)\sim e^{\lambda t}$; with $e^{-\iu\omega t}$, one has $\lambda=-\iu\omega$ and the sound-branch names interchange.

Where the three longitudinal eigenvalues are distinct, let
$\VV_\parallel(k)$ denote the matrix of right eigenvectors and
$\VV_\parallel^{-1}(k)$ the corresponding left-eigenvector
transformation. Then
\begin{equation}
	\bm L_\parallel
	=\VV_\parallel\diag(\lambda_+,\lambda_-,\lambda_h)
	\VV_\parallel^{-1},\qquad
	\widehat{\bm a}=\VV_\parallel^{-1}\widehat{\bm z},
	\label{eq:diagonalization}
\end{equation}
and $\partial_t\widehat a_j=\lambda_j\widehat a_j$.
Equivalently, for simple eigenvalues the exact spectral projectors are
\begin{equation}
	\PP_j(k)=\prod_{\ell\neq j}
	\frac{\bm L_\parallel(k)-\lambda_\ell(k)\II}
	{\lambda_j(k)-\lambda_\ell(k)},
	\qquad j\in\{+,-,h\},
	\label{eq:projectors}
\end{equation}
where the product is over the other two longitudinal branches. The
longitudinal solution is therefore exactly
\begin{equation}
	\widehat{\bm z}(k,t)=
	\sum_{j\in\{+,-,h\}}
	e^{\lambda_j(k)t}\PP_j(k)\widehat{\bm z}(k,0).
	\label{eq:exact_longitudinal}
\end{equation}
The zero-wave-number mean mode, possible eigenvalue coalescences, and
non-diagonalizable points must be treated directly using the matrix
exponential rather than equation~\eqref{eq:projectors}. Eigenvectors need
not be orthogonal: thermoviscous dynamics can be non-normal, in which
case eigenvector conditioning is relevant to inversion.

\section{Closed-form nuisance-profiled shear information}\label{app:information}
Write $b=b_s$ within this Appendix and define
\begin{equation}
L(c,T)=\frac{1-e^{-cT}}{c},\qquad L(0,T)=T.
\end{equation}
For $a\ne b$, direct integration of the temporal signatures gives
\begin{align}
I_{uu}&=L(2a,T),\\
I_{uf}&=\frac{L(a+b,T)-L(2a,T)}{a-b},\\
I_{ff}&=\frac{L(2b,T)-2L(a+b,T)+L(2a,T)}{(a-b)^2}.
\end{align}
For $a=b>0$, their continuous limits are
\begin{align}
I_{uf}&=\frac{1-e^{-2aT}(1+2aT)}{4a^2},\\
I_{ff}&=\frac{1-e^{-2aT}(1+2aT+2a^2T^2)}{4a^3}.
\end{align}
These forms establish equation~\eqref{eq:profile_limits}; near equal rates or very short times the integral or series forms avoid cancellation. In particular, setting $T\to\infty$ gives
\begin{equation}
I_{ff}-\frac{I_{uf}^2}{I_{uu}}=\frac{1}{2b(a+b)^2}.
\end{equation}
For real shear amplitudes with Gaussian noise, an efficient linear estimator attains the Cram\'er--Rao bound \citep{Kay1993}, with standard deviation $\mathcal I_s^{-1/2}$. A desired probability $p$ of relative error at most $\varepsilon_r$ therefore requires
\begin{equation}
|g|\geq\frac{\sqrt{2r_n}\,\operatorname{erf}^{-1}(p)}
{\varepsilon_r|s_0|\sqrt{I_{ff}-I_{uf}^2/I_{uu}}}.
\label{eq:coupling_boundary}
\end{equation}
Estimator bias and forward-model error are assessed separately by the nonlinear inversions in Section~\ref{sec:results_limits}.

\section{Run-to-run mismatch and shared-state information}\label{app:run_mismatch}
For the linearisation $\bm y_q=\bm\mu_q(\bm u_0)+\bm J_q\bm\epsilon_q+\bm n_q$, suppose that run-specific velocity mismatch $\bm\epsilon_q$ and measurement noise $\bm n_q$ are independent, zero-mean Gaussian variables, independent across runs, with calibrated covariances $\bm\Gamma_q$ and $\bm\Sigma_q$. Gaussian marginalisation adds their propagated covariances \citep{Stuart2010,Kay1993}:
\begin{equation}
\bm\Sigma_{q,\mathrm{eff}}=\bm\Sigma_q+\bm J_q\bm\Gamma_q\bm J_q^*,\qquad
\bm F_{\mathrm{shared}}=\sum_q\bm J_q^*\bm\Sigma_{q,\mathrm{eff}}^{-1}\bm J_q.
\label{eq:run_mismatch}
\end{equation}
Here $\bm J_q$ is evaluated about the common reference, and the covariance is held fixed in this local approximation. Correlated mismatch would instead require a joint block covariance. Arbitrary unknown run-specific velocity fields cannot be pooled into one two-polarisation inverse. The scalar-copy comparisons in this paper impose an exact common velocity trajectory; they do not test experimental reproducibility of turbulent realisations.

\section{Block-system transfer to thermal observations}\label{app:block_transfer}
The constant-gradient model isolates thermal encoding, but flow reconstruction may also benefit from intrinsic dynamics. Partition a discretised linearization into measured and target states,
\begin{equation}
	\frac{\dd}{\dd t}\begin{pmatrix}\bm x_o\\\bm x_h\end{pmatrix}
	=\begin{pmatrix}\bm A_{oo}&\bm C_{oh}\\\bm C_{ho}&\bm A_{hh}\end{pmatrix}
	\begin{pmatrix}\bm x_o\\\bm x_h\end{pmatrix},\qquad
	\bm y=\bm H_o\bm x_o+\bm n.
	\label{eq:block_dynamics}
\end{equation}
To first order in a small cross-coupling $\varepsilon\bm C_{oh}$, with zero initial observed-sector state, the hidden-to-measured thermal response is
\begin{equation}
	\bm y_h(t)=\varepsilon\int_0^t
	\bm H_o e^{\bm A_{oo}(t-s)}\bm C_{oh}
	e^{\bm A_{hh}s}\bm x_h(0)\,\dd s+O(\varepsilon^2).
	\label{eq:hidden_transfer}
\end{equation}
This expression identifies the dynamical path by which a hidden velocity perturbation can be encoded into observations. It motivates recovery experiments involving canonical shear layers, channel flows and thermally stratified backgrounds (but does not by itself establish their identifiability). For finite-dimensional discretizations, the observability condition of \citet{Kalman1963}
\begin{equation}
	\rank\begin{pmatrix}\bm H\\\bm H\bm A\\\vdots\\\bm H\bm A^{n-1}\end{pmatrix}=n
	\label{eq:kalman_general}
\end{equation}
establishes full-state uniqueness for the stated finite-dimensional model. For a target subspace, one instead restricts the full observation map to that subspace; the full-state rank condition is not imposed on unrequested degrees of freedom. Infinite-dimensional PDE observability requires additional analysis.

\end{appen}

\section*{Declaration of Interests}
The authors report no conflict of interest.

\end{document}

%% file: sections/07_results.tex
\section{Numerical results}\label{sec:discussion}
For the periodic nonlinear benchmarks, length and velocity are scaled by the inverse fundamental wave number and a fixed reference speed $U_0$. The domain is $[0,2\pi)^3$. With $Re=U_0L/\nu$ and $Pr=\nu/\alpha$, the equations are
\begin{subequations}\label{eq:nonlinear_forward}
\begin{align}
\partial_t\bm u+\bm u\cdot\nabla\bm u&=-\nabla p+Re^{-1}\nabla^2\bm u,\\
\nabla\cdot\bm u&=0,\\
\partial_t\theta_q+\bm u\cdot\nabla\theta_q&=(Re\,Pr)^{-1}\nabla^2\theta_q-\bm u\cdot\bm G_q.
\end{align}
\end{subequations}
Here $p$ is scaled by $\rho_0U_0^2$, and $\theta_q$ is the periodic perturbation in $T_q=T_0+\bm G_q\cdot\xx+\theta_q$. Only periodic fields enter the Fourier solver. Different $q$ identify distinguishable passive-scalar probes or repeatable experiments sharing one velocity state. They are separate scalar records, rather than a single scalar field with a superimposed background gradient $\sum_q\boldsymbol{G}_q$. The five-state local diagnostic, global Stokes inverse, linear Couette calculation and nonlinear channel probes use their own state spaces and observation operators. Their information magnitudes require the corresponding units and normalisations.

The periodic nonlinear solver uses Fourier pseudospectral products \citep{Canuto2006}, strict componentwise two-thirds truncation, a Leray projection and fourth-order integrating-factor Runge--Kutta advancement in double precision. The Couette calculation uses boundary-conforming Legendre trial spaces. The channel solver uses horizontal Fourier and wall-normal divergence-free Galerkin spaces. Section~\ref{sec:verification} reports spatial, temporal and adjoint checks. Large nonlinear inversions use forward and discrete-adjoint actions instead of an assembled dense observability Gramian.

\subsection{Pressure-mediated activation of an initially silent thermal pathway}\label{sec:results_activation}
\begin{figure}[!htbp]
\centering\includegraphics[width=\textwidth]{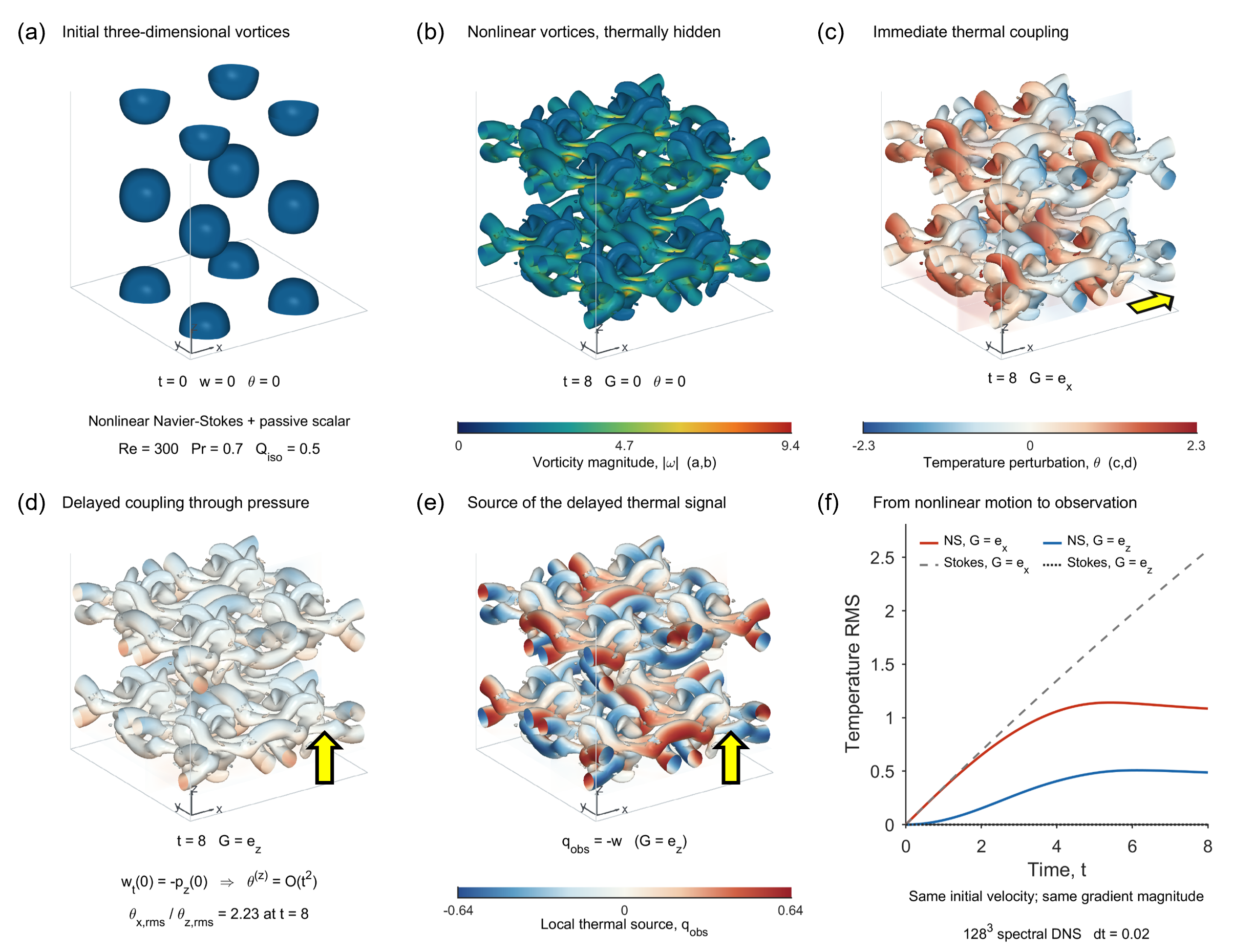}
\caption{Nonlinear activation and directional selectivity of 
		thermal observations in Taylor--Green flow. The periodic cube 
		is $[0,2\pi)^3$, $Re=300$, $Pr=0.7$, and initial scalar 
		perturbations vanish. 
		(a,b) Common $Q=0.5$ isosurfaces at $t=0$ and $8$, coloured 
		by vorticity magnitude. With $\boldsymbol{G}=\boldsymbol{0}$, 
		temperature perturbations remain zero.
		(c,d) The same velocity trajectory with 
		$\boldsymbol{G}=\boldsymbol{e}_x$ and $\boldsymbol{e}_z$, 
		respectively; colours show temperature perturbations on 
		a common absolute scale. Gold arrows indicate gradient 
		directions and translucent slices give spatial context. 
		Note the visibly weaker thermal amplitude in (d) than 
		in (c) at the same observation time $t=8$, reflecting 
		the directional selectivity of thermal encoding. 
		The streamwise-gradient signal emerges at $O(t)$, whereas 
		pressure-induced vertical velocity gives rise to a delayed 
		$O(t^2)$ vertical-gradient signal.
		(e) Local scalar source $q_{\mathrm{obs}}=-w$ for the 
		vertical probe on the same vortex surface.
		(f) Full-volume thermal RMS for nonlinear Navier--Stokes 
		and linear Stokes evolution. Temperature labels $x$ and $z$ 
		indicate gradient configurations, not differentiation.
		The nonlinear grid is $128^3$ with $\Delta t=0.02$.}\label{fig1}
\end{figure}

The Taylor--Green initial condition is
\begin{equation}
\bm u_{\rm TG}=(\sin x\cos y\cos z,-\cos x\sin y\cos z,0),\qquad \theta_q(0)=0.
\label{eq:TG_initial}
\end{equation}
Figure~\ref{fig1}(a,b) first isolates the need for thermal encoding. With $\bm G=0$, the unique solution of the homogeneous scalar problem remains $\theta=0$, despite nonlinear vortex deformation. A streamwise gradient $\bm G=\bm e_x$ gives an immediate source $-u_x$ and the prompt response in Figure~\ref{fig1}(c). A vertical gradient initially samples $w=0$ and therefore has no first-order response in time.

The delayed response follows from incompressibility pressure. At $t=0$, vertical advection and diffusion of $w$ vanish, whereas
\begin{equation}
\left.\partial_tw\right|_0=-\left.\partial_zp\right|_0
=\frac{(\cos2x+\cos2y)\sin2z}{8}.
\label{eq:TG_pressure_activation}
\end{equation}
Consequently,
\begin{subequations}\label{eq:TG_onset}
\begin{align}
\theta^{(x)}&=-t\sin x\cos y\cos z+O(t^2),\\
\theta^{(z)}&=-\frac{t^2}{16}(\cos2x+\cos2y)\sin2z+O(t^3),\\
\theta^{(x)}_{\rm rms}&\sim\frac{t}{\sqrt8},\qquad
\theta^{(z)}_{\rm rms}\sim\frac{t^2}{16\sqrt2}.
\end{align}
\end{subequations}
The measured early-time exponents, $0.9957$ and $1.9920$, agree with these onset orders; Figure~\ref{fig7}(d) checks the amplitudes as well. Since the curl of a pressure gradient vanishes at constant density, pressure supplies no vorticity source. It redistributes velocity components to enforce incompressibility and thereby opens the projection sampled by the vertical thermal gradient. Buoyancy and baroclinic generation are absent from this model.

The local source $q_{\rm obs}=-\bm u\cdot\bm G$ in Figure~\ref{fig1}(e) identifies where velocity enters the scalar equation. Its integrated consequence is
\begin{equation}
\frac12\frac{\dd}{\dd t}\langle\theta_q^2\rangle
=\langle\theta_qq_{\rm obs}\rangle-\alpha\langle|\nabla\theta_q|^2\rangle,
\qquad \alpha=(Re\,Pr)^{-1},
\label{eq:scalar_variance_balance}
\end{equation}
where $\langle\cdot\rangle$ is a volume average. The source creates scalar amplitude, while its correlation with $\theta_q$ produces scalar variance. It is not a conservative conversion of kinetic energy into heat. Figure~\ref{fig1}(f) shows a vertical signal under nonlinear evolution and an exactly zero signal under Stokes evolution. At $t=8$, the streamwise-to-vertical thermal root-mean-square (RMS) ratio is $2.225$. This establishes directional visibility. The initial delayed response is quadratic in the Taylor--Green velocity amplitude, so it does not imply arbitrary initial-field identifiability.
The temperature colours in Figure~\ref{fig1}(c,d) represent the accumulated history of motion across the imposed isotherms, while panel (e) shows its instantaneous source. Advection transports these perturbations and diffusion smooths them, so source extrema and temperature extrema need not coincide on the vortex surfaces. For the vertical probe, the doubled spatial harmonics in equation~\eqref{eq:TG_onset} arise from the quadratic momentum forcing, giving a spatial as well as temporal signature of the delayed pathway.

\FloatBarrier

\subsection{Gradient geometry converts visibility into modal recovery}\label{sec:results_modal}
\begin{figure}[!htbp]
\centering\includegraphics[width=\textwidth]{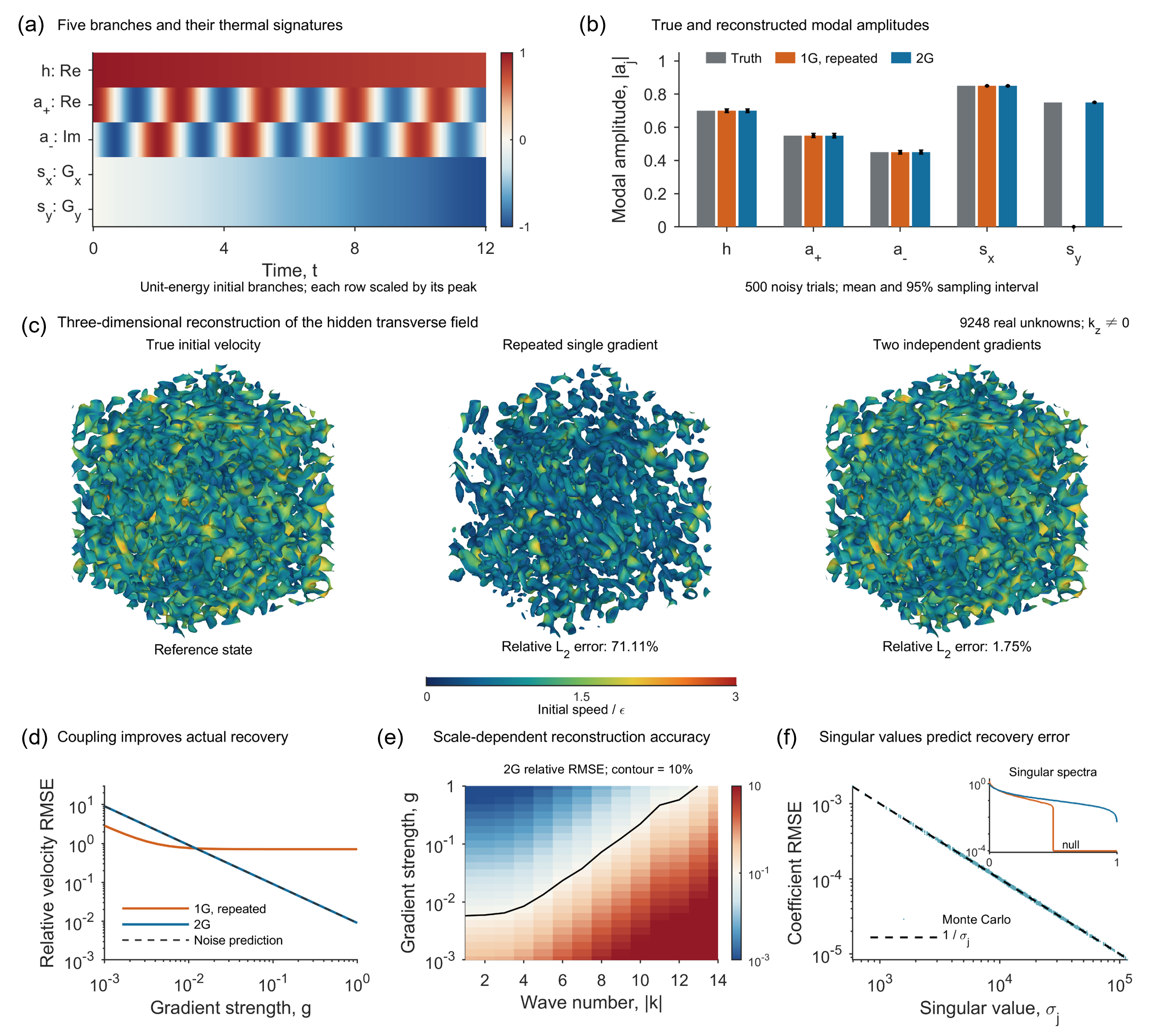}
\caption{Thermal coupling and reconstruction of hidden hydrodynamic modes. (a) Thermal signatures of the entropy, two acoustic and two transverse branches in the local five-state model. Rows are peak-normalised for display; the real quadrature is shown except for the negative acoustic branch. (b) True and estimated modal magnitudes: means and central $95\%$ sampling intervals from $500$ noisy inversions. (c) Broadband initial Stokes velocity and repeated-gradient/two-gradient reconstructions with a common $Q$ threshold and speed scale. The target contains $9248$ real coefficients with $|k_x|,|k_y|\le8$ and $1\le|k_z|\le8$; initial temperature is known to vanish. At $g=0.5$, velocity errors are $71.11\%$ and $1.75\%$. (d) Actual velocity root-mean-square error (RMSE) versus gradient magnitude, central $68\%$ sampling intervals and full-rank covariance prediction. (e) Two-gradient RMSE by shell and gradient magnitude; the contour denotes $10\%$ error. (f) Error along measured singular directions versus $1/\sigma_j$; exact zeros use a display floor. Each design uses two independent records over $T=12$ with matched gradient and noise budgets.}\label{fig2}
\end{figure}

Figure~\ref{fig2} distinguishes a local five-state diagnostic from a broadband inverse. The local diagnostic parameterises the initial state in the homogeneous thermoviscous eigenbasis of section~\ref{sec:modal}, with fixed physical energy metric $\diag[b,1,b/(\gamma-1),1,1]$. A prescribed transverse gradient adds frozen-coefficient scalar forcing. This is a local diagnostic rather than an exact global ideal-gas equilibrium with nonuniform temperature. The entropy, acoustic and shear signatures in Figure~\ref{fig2}(a) are peak-normalised for display only. The complex amplitudes in Figure~\ref{fig2}(b) are recovered from absolute noise-weighted data; the three acquisitions have complex ranks $3$, $4$ and $5$.

The local coefficients are $b=1$, $\gamma=1.4$, $\nu=Re^{-1}$, $\nu_L=4\nu/3$ and $\chi=\gamma/(Re\,Pr)$, with $Re=300$, $Pr=0.7$ and $\kk=(0,0,2)$. In their respective fixed normalised coordinates, the local and global continuous-time noise scales are $\eta_5=0.01$ and $\eta_n=10^{-4}$. Global observation rows carry $\sqrt{w_t}/\eta_n$, where $w_t$ is the temporal quadrature weight. Neither display normalisation nor quadrature refinement changes the physical signal-to-noise comparison.

For an orthonormal transverse basis $\bm E_\perp$, the maximum single-gradient coupling satisfies
\begin{equation}
\|\bm E_\perp^{\TT}\bm G\|^2
=\bm G^{\TT}\left(\bm I-\frac{\kk\kk^{\TT}}{k^2}\right)\bm G
=|\bm G|^2\sin^2\phi,
\label{eq:angular_coupling}
\end{equation}
where $\phi$ is the angle between $\bm G$ and $\kk$. The weakest of the two transverse directions remains invisible. For two gradients, equation~\eqref{eq:projected_det} gives the coplanar exception directly: $x$ and $y$ gradients give full transverse rank only when $k_z\ne0$. 

The broadband Stokes inverse uses $Re=300$, $Pr=0.7$, known zero initial scalar and initial velocity RMS $10^{-3}$. It estimates $9248$ real coefficients from two records over $T=12$. Repeated $g\bm e_x$ and independent $g\bm e_x,g\bm e_y$ acquisitions have equal record counts, gradient magnitudes and noise budgets. At $g=0.5$, the initial-velocity error decreases from $71.11\%$ to $1.75\%$, while vorticity error decreases from $70.77\%$ to $2.65\%$. The repeated-gradient error lies near its $71.11\%$ noise-free projection floor. Denser sampling of that orientation cannot recover the missing polarisation. The missing polarisation in the repeated-gradient reconstruction alters the superposition of velocity 
components and consequently distorts the reconstructed 
vortex geometry, as illustrated in Figure~\ref{fig2}(c).
Independent gradients restore the complementary velocity 
projection, thereby improving the reconstruction of 
the three-dimensional vortex structure.

On a full-rank target, write the whitened matrix as $\widetilde{\bm M}=\bm\Sigma^{-1/2}\bm M=\bm U_M\bm S_M\bm V_M^*$. For unit whitened Gaussian noise, the unregularised linear-Gaussian least-squares inverse gives \citep{Kay1993}
\begin{equation}
\operatorname{Var}[\bm v_j^*(\widehat{\bm\xi}-\bm\xi)]=\sigma_j^{-2},\qquad
\mathbb E\|\widehat{\bm\xi}-\bm\xi\|^2=\sum_j\sigma_j^{-2}.
\label{eq:singular_covariance}
\end{equation}
Figure~\ref{fig2}(d,e) show the dependence of reconstruction 
accuracy on gradient magnitude and wavenumber. 
The scale-dependent deterioration has a physical origin: 
both the viscous lifetime $(\nu k^2)^{-1}$ and the thermal 
memory $(\alpha k^2)^{-1}$ decrease with increasing $k$, 
reducing the accumulated thermal signature of small-scale 
velocity disturbances. Consequently, progressively 
stronger thermal gradients are required to distinguish 
finer modes at a fixed measurement-noise level. 
Figure~\ref{fig2}(f) compares the covariance prediction in 
equation~(7.7) with the actual inversion errors. 
Structural zeros are excluded from the variance formula 
and contribute unresolved projection error instead.

\FloatBarrier

\subsection{Energetic and informative shear-flow dynamics have different optima}\label{sec:results_couette}
\begin{figure}[!htbp]
\centering\includegraphics[width=\textwidth]{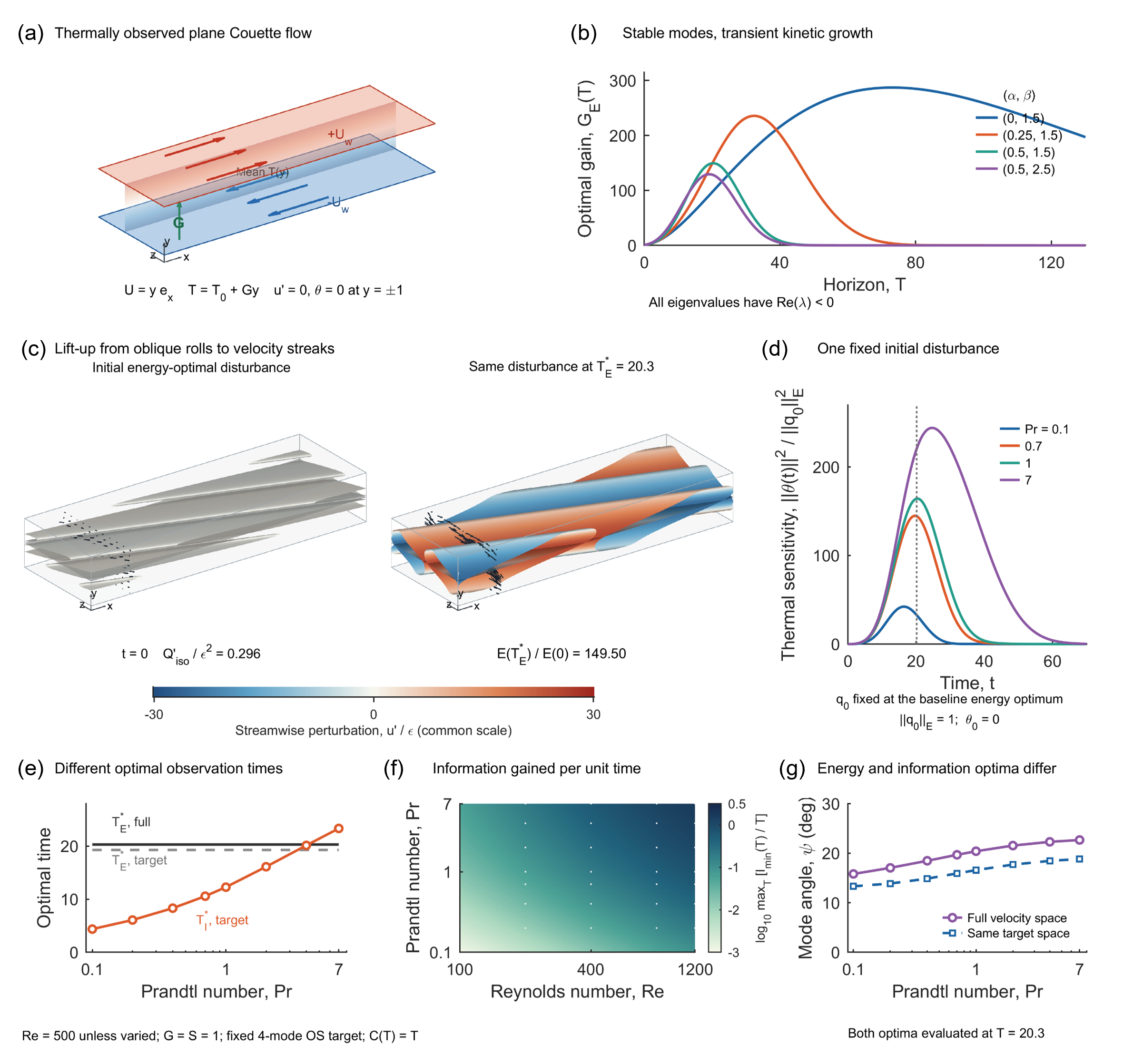}
\caption{Non-normal amplification and finite-time thermal information in plane Couette flow. (a) Numerical realisation of the plane Couette configuration 
	introduced in Figure~\ref{fig:setup}(a), with wall-maintained base velocity 
	$\boldsymbol{U}=y\boldsymbol{e}_x$ and background temperature 
	$\overline{T}=T_0+Gy$ on $-1\leq y\leq1$. (b) Optimal kinetic gains for four wavevector pairs, each horizon using its own optimiser. (c) A fixed energy-optimal initial disturbance evolved to $T_E^*=20.3052$, with common perturbation-$Q$ and $u'/\epsilon$ scales. (d) Thermal sensitivity of that disturbance at different $Pr$ with zero initial temperature. (e) Full-space and target-restricted energy-optimal times compared with $T_I^*=\arg\max_T[I_{\min}(T)/T]$. (f) Maximum weakest-direction information per time across $Re,Pr$; dots identify $40$ calculated cases and the display uses bilinear interpolation in logarithmic parameter coordinates. (g) Kinetic angles between energy-optimal and best-observed initial states at the common energy-optimal horizon. Unless varied, $Re=500$, $Pr=0.7$, $(\alpha_x,\beta_z)=(0.5,1.5)$ and $S=G=1$. The target comprises four kinetic-orthonormal viscous Orr--Sommerfeld modes.}\label{fig3}
\end{figure}

Figure~\ref{fig3}(a) illustrates the plane Couette configuration 
used in the present numerical analysis, corresponding 
to the general schematic in figure~\ref{fig:setup}(a). 
The prescribed base velocity and background temperature 
are $\boldsymbol{U}=Sy\boldsymbol{e}_x$ and 
$\overline{T}=T_0+Gy$, respectively, with no-slip 
and fixed-temperature boundary conditions at $y=\pm1$. For a Fourier factor $\exp[\iu(\alpha_xx+\beta_zz)]$, define wall-normal velocity $v$, wall-normal vorticity $\eta=\iu\beta_zu-\iu\alpha_xw$, and $\Delta=D_y^2-\alpha_x^2-\beta_z^2$. The Orr--Sommerfeld, Squire and passive-temperature equations are \citep{SchmidHenningson2001}
\begin{subequations}\label{eq:couette_OSST}
\begin{align}
\Delta\partial_tv&=-\iu\alpha_xSy\Delta v+Re^{-1}\Delta^2v,\\
\partial_t\eta&=-\iu\alpha_xSy\eta+Re^{-1}\Delta\eta-\iu\beta_zSv,\\
\partial_t\theta&=-\iu\alpha_xSy\theta+(Re\,Pr)^{-1}\Delta\theta-Gv.
\end{align}
\end{subequations}
At $y=\pm1$, $v=D_yv=\eta=\theta=0$. The lift-up mechanism \citep{Landahl1980} acts through $v\to\eta$, in parallel with the thermal pathway $v\to\theta$. Strong streak amplification need not produce a proportionally stronger independent thermal signature.

Wall-normal motion carries fluid between regions of different mean streamwise speed, producing the alternating high- and low-speed streaks in Figure~\ref{fig3}(c). The same displacement across the mean temperature gradient generates thermal contrast. However, kinetic-energy production depends on $-S\langle u v\rangle$, whereas scalar-variance production depends on $-G\langle\theta v\rangle$. These different correlations explain why a strongly amplified streak and a strongly informative thermal disturbance need not have the same initial structure or timing.

For $\bm q_u=(v,\eta)^{\TT}$ and $k_\parallel^2=\alpha_x^2+\beta_z^2$, use the kinetic norm
\begin{equation}
\|\bm q_u\|_E^2=\frac12\int_{-1}^1\frac{|D_yv|^2+k_\parallel^2|v|^2+|\eta|^2}{k_\parallel^2}\,\dd y,
\qquad G_E(T)=\max_{\bm q_{u0}\ne0}\frac{\|e^{\bm A_uT}\bm q_{u0}\|_E^2}{\|\bm q_{u0}\|_E^2}.
\label{eq:couette_gain}
\end{equation}
Each horizon selects its own optimiser in Figure~\ref{fig3}(b). Panels (c,d) follow one fixed optimiser chosen at the baseline energy peak, with $\theta_0=0$. At $Re=500$ and $(\alpha_x,\beta_z)=(0.5,1.5)$, the gain reaches $149.50$ at $T_E^*=20.305$. All eigenvalues remain stable: amplification results from non-normal propagation \citep{Schmid2007}.

Let $\bm P$ contain four prescribed kinetic-orthonormal viscous Orr--Sommerfeld initial modes, with zero initial Squire component. For distributed interior scalar observations with fixed identity noise metric, define
\begin{equation}
I_{\min}(T)=\lambda_{\min}[\bm P^*\bm W_{uu}(T)\bm P],\qquad
T_I^*=\arg\max_T\frac{I_{\min}(T)}{T}.
\label{eq:couette_efficiency}
\end{equation}
The linear acquisition cost $C(T)=T$ is explicit. Indeed,
\begin{equation}
\partial_T\bm W_o=e^{\bm A^*T}\bm H^*\bm R^{-1}\bm H e^{\bm AT}\succeq0,
\label{eq:information_monotonicity}
\end{equation}
so accumulated information cannot decrease with duration. At $Pr=0.7$, $T_I^*=10.571$, preceding the full-space energy optimum and the energy optimum $19.281$ on the same target. Figure~\ref{fig3}(f) extends the information-per-time comparison across $Re$ and $Pr$. It is not a measured reconstruction probability.

At fixed $Re$, increasing $Pr$ reduces thermal diffusion without changing the velocity propagator. Thermal contrast then persists longer, consistent with the later sensitivity peaks and information-optimal horizons in Figure~\ref{fig3}(d,e). Once viscous decay has removed the velocity forcing and the scalar response is fading, additional observations contribute little new information, while the acquisition time continues to increase.

The phase-invariant angle between unit energy-optimal and best-observed states is
\begin{equation}
\psi(T)=\cos^{-1}|\langle\bm q_E(T),\bm q_O(T)\rangle_E|.
\label{eq:kinetic_angle}
\end{equation}
Here, $\boldsymbol{q}_O$ maximises thermal information 
and differs from the weakest direction defining $I_{\min}$. 
Figure~\ref{fig3}(g) quantifies the geometric misalignment between 
the energy-optimal and best-observed initial disturbances. 
At the common baseline energy-optimal horizon, the 
full-space and target-restricted angles are $19.68^\circ$ 
and $15.92^\circ$, respectively. 
The non-zero angles demonstrate that the initial disturbance 
producing the largest kinetic-energy amplification does 
not necessarily generate the strongest thermal signature. 
Physically, kinetic amplification benefits from the 
redistribution of momentum through the lift-up mechanism, 
whereas thermal information depends on the time-integrated 
advection of the imposed wall-normal temperature gradient. 
The persistence of this misalignment within the same target 
subspace indicates that the distinction is not merely a 
consequence of comparing different admissible state spaces, 
but reflects the different physical mechanisms governing 
hydrodynamic amplification and thermal observability.

\FloatBarrier

\subsection{Thermal-only nonlinear recovery preserves dynamics beyond assimilation}\label{sec:results_nonlinear}
\begin{figure}[!htbp]
	\centering\includegraphics[width=\textwidth]{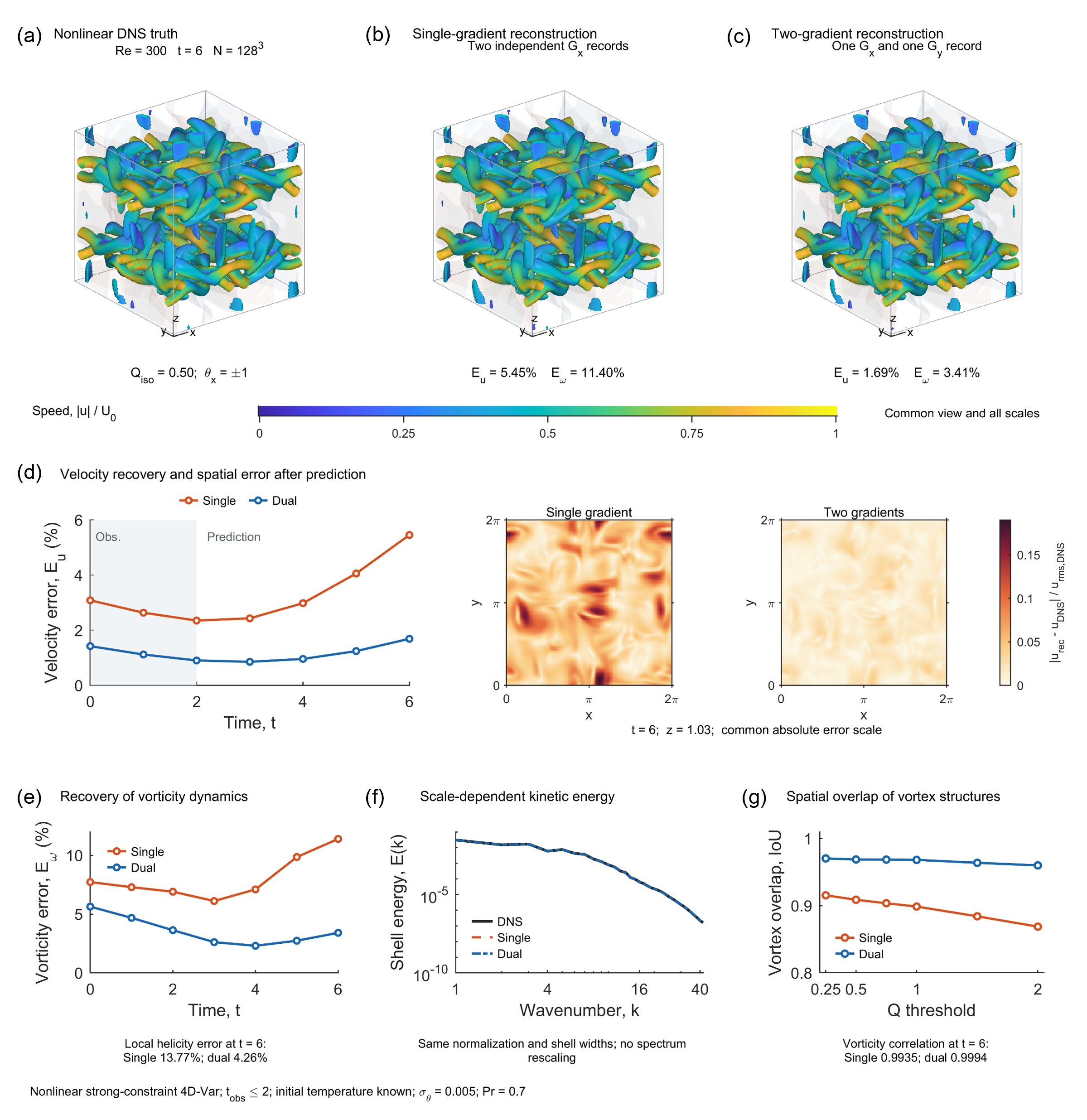}
	\caption{Nonlinear reconstruction and uncorrected prediction from temperature images. (a) True perturbed Taylor--Green velocity at $t=6$. (b,c) Reconstructions from repeated $G_x$ and independent $G_x,G_y$ records. Views share $Q=0.5$, camera and speed scale, with faint $\theta_x=\pm1$ surfaces. (d) Full-volume velocity error through assimilation and forecast; final slices share global-RMS normalisation. Shading marks the observation interval. (e) Vorticity error and final local-helicity errors. (f) Absolute shell spectra. (g) Intersection-over-union of true and reconstructed $Q$ masks with vector-vorticity correlations. The cube has $Re=300$, $Pr=0.7$; only initial velocity is estimated. Both designs assimilate twenty $16^3$ scalar images at $0.2\le t\le2$, with pixel-noise standard deviation (SD) $0.005$, the same prior and finite iteration schedule. No observations are used after $t=2$.}\label{fig4}
\end{figure}

Figure~\ref{fig4} adds an independently generated solenoidal Fourier perturbation of vector RMS $0.04$ to the background $0.7\bm u_{\rm TG}$. Its wave numbers satisfy $2\le|\kk|\le5$, but the inverse is not restricted to that true band or given its coefficients. Temperature initial conditions, transport, boundaries and gradients are known. Only the initial velocity is estimated by strong-constraint nonlinear four-dimensional variational assimilation (4D-Var) \citep{LeDimet1986}:
\begin{equation}
\bm u_0=\bm u_b+\mathcal L\bm a,\qquad
\mathcal L=0.3\mathcal P_{\rm div}[1+(|\kk|/5)^6]^{-1/2},
\label{eq:nonlinear_control}
\end{equation}
where $\mathcal P_{\rm div}$ is the Fourier Leray projection. The objective is
\begin{equation}
J(\bm a)=\frac{1}{2N_tN_r\sigma_\theta^2}
\sum_{n,r}\langle|\mathcal H\theta_{j(r)}(t_n;\bm a)-\bm y_{nr}|^2\rangle_{\rm pix}
+\frac{\beta_{\rm reg}}2\|\bm a\|^2.
\label{eq:nonlinear_cost}
\end{equation}
Here $N_t=10$, $N_r=2$, $t_n=0.2n$, $\sigma_\theta=0.005$ and $\beta_{\rm reg}=10^{-3}$. The sensor retains $|k_x|,|k_y|,|k_z|\le6$ and evaluates $16^3$ volumetric scalar pixels. Each design contains twenty images. The nonlinear equations are enforced at every trial using a discrete adjoint \citep{GilesPierce2000} and the same finite limited-memory Broyden--Fletcher--Goldfarb--Shanno (L-BFGS) continuation schedule \citep{LiuNocedal1989}. 

The views in Figure~\ref{fig4}(a--c) are evaluated at $t=6$, four time units after the last observation. They test uncorrected prediction. Common vortex thresholds, camera settings and speed scales make geometry directly comparable. Define
\begin{equation}
E_u=\frac{\|\bm u_{\rm rec}-\bm u_{\rm DNS}\|_2}{\|\bm u_{\rm DNS}\|_2},\qquad
E_\omega=\frac{\|\bm\omega_{\rm rec}-\bm\omega_{\rm DNS}\|_2}{\|\bm\omega_{\rm DNS}\|_2},
\label{eq:field_errors}
\end{equation}
where DNS denotes the direct numerical simulation reference. At $t=6$, repeated and independent gradients give $E_u=5.455\%$ and $1.690\%$, and $E_\omega=11.402\%$ and $3.412\%$. Prior-only errors are $48.18\%$ and $76.35\%$ for velocity and vorticity.
Figure~\ref{fig4}(d) compares the temporal evolution of the 
velocity reconstruction error during the assimilation 
and subsequent forecast intervals. The lower error 
obtained with independent gradients persists beyond 
$t=2$, when thermal observations are no longer available. 
This indicates that the complementary thermal projections 
provide a more accurate estimate of the initial velocity 
state, rather than merely improving the fit to the 
observed temperature fields. The final spatial error 
maps further illustrate the improved recovery of the 
velocity distribution.
Figure~\ref{fig4}(e) further examines the reconstruction of 
velocity-gradient-dependent quantities. At $t=6$, 
independent gradients reduce the vorticity error from 
$11.40\%$ to $3.41\%$ and the local-helicity error from 
$13.77\%$ to $4.26\%$. The greater sensitivity of vorticity 
to reconstruction errors follows from the wavenumber 
weighting introduced by the curl operator, as expressed 
in equation~\eqref{eq:vorticity_error_weight}. The reduction in local-helicity error 
additionally indicates improved recovery of the local 
relationship between velocity and vorticity. These results 
suggest that complementary thermal observations improve 
not only the velocity magnitude but also the internal 
organisation of the reconstructed flow.
Normalised by the independent perturbation's own RMS, the initial perturbation errors are $38.71\%$ and $17.86\%$ for the two designs. Thus the smaller full-field errors should not be assigned to the hidden perturbation itself.

\begin{figure}[htbp]\centering
		\includegraphics[width=.98\linewidth]{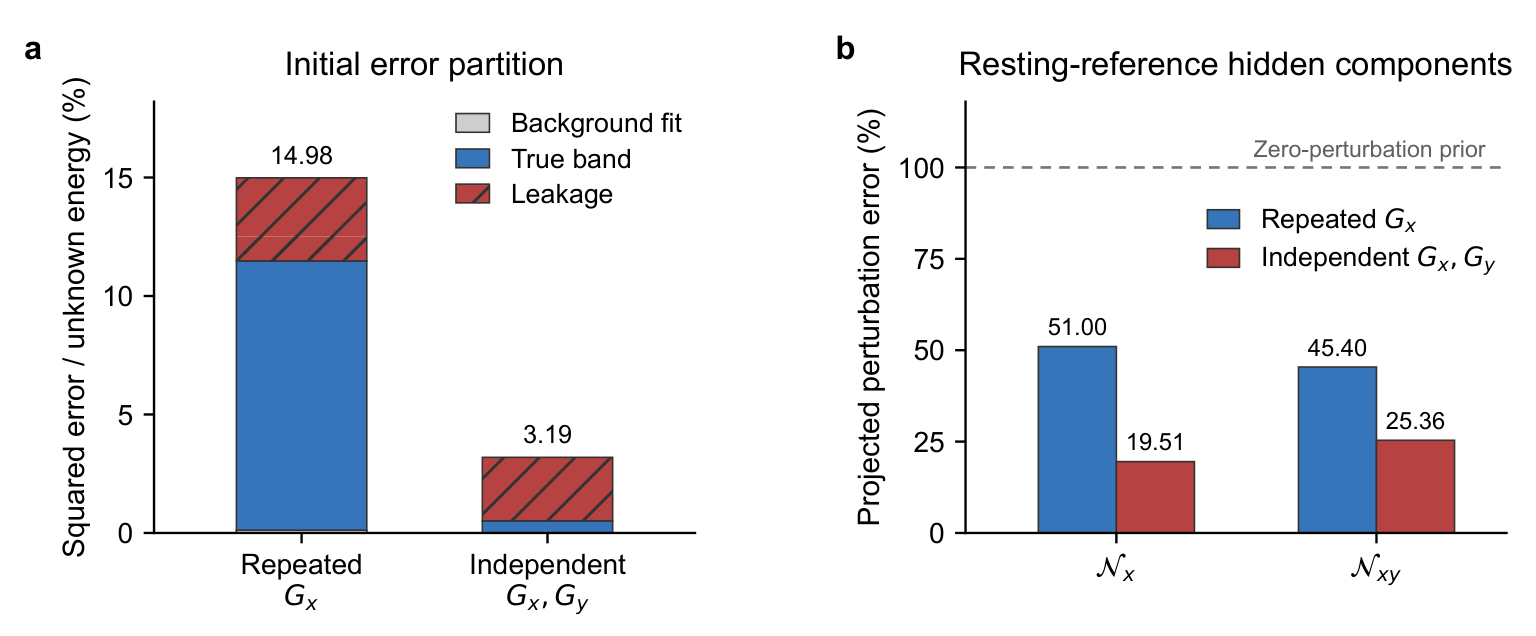}
		\caption{Taylor--Green initial disturbance at $Re=300$, $Pr=0.7$. (a) Squared-error contributions relative to the true disturbance energy. (b) RMS error on each resting-reference null subspace, relative to its own true projected norm. Both panels use one saved initial state and one paired noise realisation.}\label{fig:unknown_diagnostics}
	\end{figure}

	To isolate the unknown disturbance at $t=0$, let $\bm b=\bm u_{\rm TG}$ and use the volume-RMS inner product to define
	\begin{equation}
		\widehat A=\langle\bm b,\bm u_{\rm rec,0}\rangle/\|\bm b\|^2,\qquad
		\delta\bm u^\perp_{\rm rec,0}=\bm u_{\rm rec,0}-\widehat A\bm b .
	\end{equation}
	The true perturbation $\delta\bm u_0$ occupies a Fourier band disjoint from the background, with $\|\delta\bm u_0\|=0.04$ and $\|\bm b\|=0.5$. If $M_B$ projects onto $2\le |\kk|\le5$ and $\bm e=\delta\bm u^\perp_{\rm rec,0}-\delta\bm u_0$, orthogonality gives
	\begin{equation}
		\frac{\|\bm u_{\rm rec,0}-\bm u_0\|^2}{0.04^2}
		=\frac{(\widehat A-1)^2\|\bm b\|^2+\|M_B\bm e\|^2+\|(I-M_B)\bm e\|^2}{0.04^2}.
	\end{equation}
	\begin{table}\centering
		\begin{tabular}{lrr}\toprule
			Initial-state diagnostic & Repeated $G_x$ & Independent $G_x,G_y$\\\midrule
			Fitted background amplitude & 0.997272 & 1.000007\\
			Total relative velocity error & 3.09\% & 1.42\%\\
			Full error / perturbation RMS & 38.71\% & 17.86\%\\
			Background-orthogonal error / perturbation RMS & 38.56\% & 17.86\%\\
			True-band error / perturbation RMS & 33.71\% & 7.14\%\\
			Out-of-band error / perturbation RMS & 18.73\% & 16.37\%\\
			Resting $x$-gradient null-component error & 51.00\% & 19.51\%\\
			Resting two-gradient null-component error & 45.40\% & 25.36\%\\\bottomrule
		\end{tabular}
		\caption{Initial-state diagnostics for the same Taylor--Green disturbance and paired noise. The last two rows use the true projected disturbance RMS as denominator.}\label{tab:disturbance}
	\end{table}
	For the last two rows of Table~\ref{tab:disturbance}, the relative error is $\|N\bm e\|/\|N\delta\bm u_0\|$. The resting single-gradient projector $N_x$ selects transverse polarisations perpendicular to $\bm e_x$ (both transverse directions when $\kk\parallel\bm e_x$). For $x,y$ gradients, $N_{xy}$ retains the vertical velocity at nonzero modes with $k_z=0$. The projected fractions of true disturbance energy are 52.24\% and 8.44\%, respectively. Both reconstructions improve on the zero-disturbance prior, whose error is 100\% for either projection. With independent gradients, out-of-band leakage accounts for about 84\% of the remaining background-orthogonal squared error. These diagnostics measure initial-state estimation error before the forecast.
	Figure~\ref{fig:unknown_diagnostics} shows that independent gradients reduce errors within the true disturbance band and on the resting-reference null subspaces compared with repeated gradients, while out-of-band leakage dominates the remaining error.

The remaining leakage means that the estimated initial correction contains Fourier components absent from the true disturbance. A small total-flow error can conceal this mismatch because the known background carries most of the kinetic energy. Separating the disturbance band therefore tests which part of the unknown motion has actually been recovered.

For unit-width Fourier shells, the spectra retain absolute normalisation,
\begin{equation}
E(k)=\frac12\sum_{k-1/2\le|\kk'|<k+1/2}|\widehat{\bm u}(\kk')|^2,
\label{eq:absolute_spectrum}
\end{equation}
so $\sum_kE(k)$ is kinetic energy per volume. 
Figure~\ref{fig4}(f) compares the absolute kinetic-energy spectra 
of the reference and reconstructed velocity fields. 
The spectral agreement indicates that the thermal 
inversions reproduce the distribution of kinetic energy 
across the resolved spatial scales. However, shell 
averaging eliminates information about Fourier phase 
and individual modal orientations. Consequently, similar 
energy spectra may coexist with appreciable differences 
in vortex position, deformation and local velocity 
gradients. The spectral comparison must therefore be 
interpreted alongside the spatial errors in Figures~\ref{fig4}(d,e) 
and the structural diagnostics in Figure~\ref{fig4}(g).
To test spatial phase and vortex location, define $\mathcal V(Q_c)=\{\xx:Q(\xx)>Q_c\}$, where $Q=-\operatorname{tr}[(\nabla\bm u)^2]/2$ is the second velocity-gradient invariant discussed by \citet{JeongHussain1995}, and
\begin{equation}
\operatorname{IoU}(Q_c)=\frac{|\mathcal V_{\rm rec}(Q_c)\cap\mathcal V_{\rm DNS}(Q_c)|}{|\mathcal V_{\rm rec}(Q_c)\cup\mathcal V_{\rm DNS}(Q_c)|}.
\label{eq:vortex_iou}
\end{equation}
The final vector-vorticity correlations are $0.99348$ and $0.99942$. Local-helicity errors for $h_{\rm loc}=\bm u\cdot\bm\omega$ are $13.77\%$ and $4.26\%$.

For incompressible flow, $Q=(\|\bm\Omega\|_F^2-\|\bm S\|_F^2)/2$, with $\bm S$ and $\bm\Omega$ the symmetric and antisymmetric velocity-gradient tensors. The displayed positive-$Q$ surfaces therefore identify regions where rotation exceeds strain. Their overlap and the error slices test vortex position and deformation, while helicity tests velocity--vorticity alignment. This explains why the improved spatial agreement in Figure~\ref{fig4} is informative even when the shell-energy spectra are already close: shell averaging does not retain spatial phase.

\subsection{Turbulent recovery depends on scale, wall distance and observation band}\label{sec:results_channel}
The channel probes use four time-separated developed velocity states from the public RHEA dataset of \citet{Portero2025}. Source member IDs $40$, $34$, $232$ and $277$ identify files rather than temporal order. With $h=u_\tau=1$, the domain is $4\pi\times2\times4\pi/3$, $\nu=1/180$, and the known forcing is $+\bm e_x$. Velocity is no-slip at $y=\pm1$, scalar perturbations satisfy homogeneous Dirichlet wall conditions, and the fields are horizontally periodic. Each probe starts from known zero scalar and lasts $T=0.1h/u_\tau$, or $T^+=Tu_\tau^2/\nu=18$. These are short thermal probes of developed velocity states, rather than a statistically stationary scalar database.

A streamwise gradient also produces a plane-mean scalar by mean-flow advection. This evolution is retained in the PDE, while the sensor removes only its horizontal mean. No compensating source is added. Each two-record design observes $16$ internal wall-normal planes, $32\times32$ horizontal points and ten times, with Gaussian blur and $|m_x|,|m_z|\le12$. Scalar-noise SD is $0.005$. The velocity-assisted design uses streamwise-velocity noise SD $0.05$. The initial mean is known and the fluctuation prior is zero. Nonlinear 4D-Var uses an energy-normalised coefficient penalty and a common coarse/fine iteration budget.

\begin{figure}[!htbp]
\centering\includegraphics[width=\textwidth]{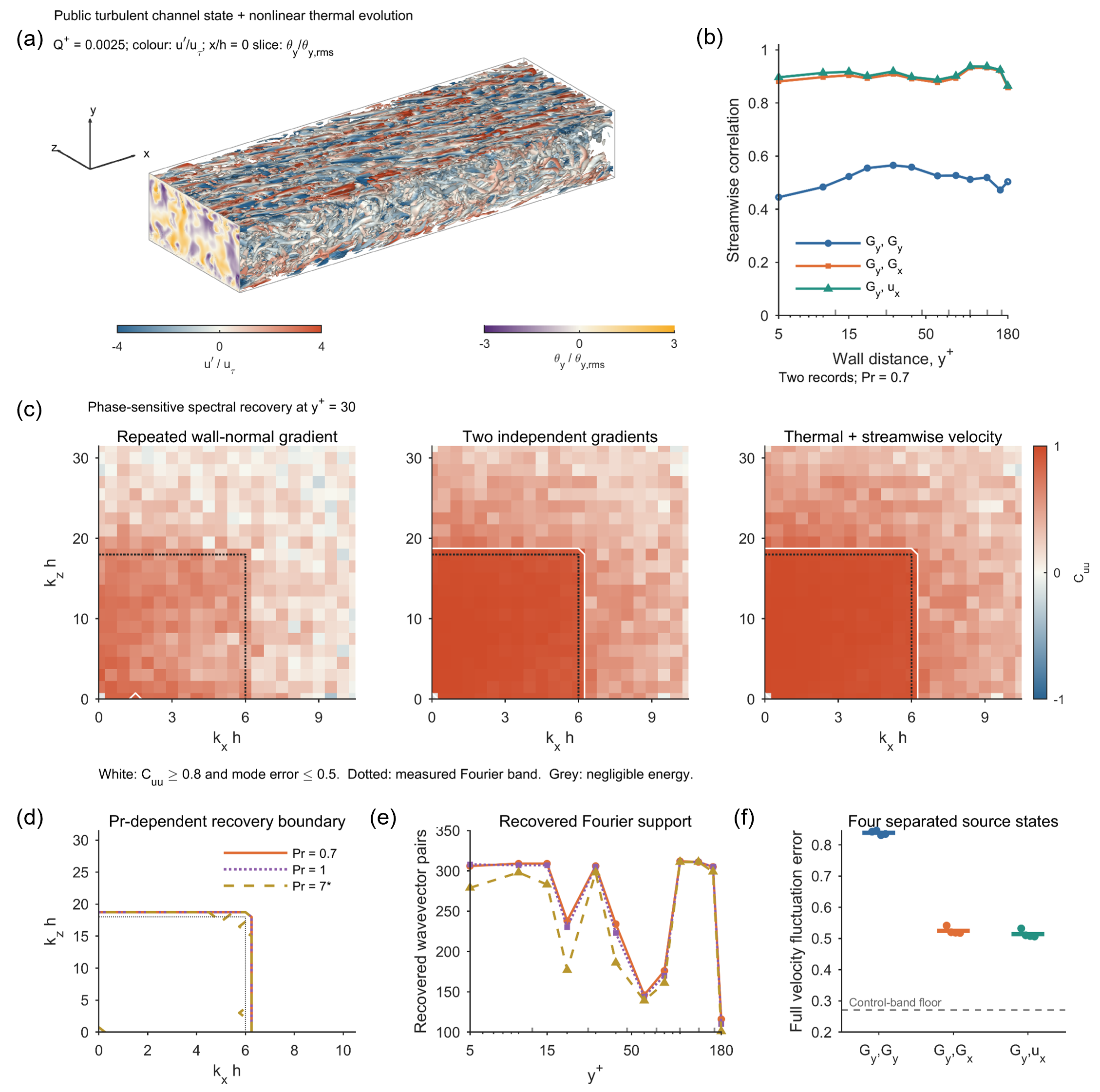}
\caption{Scale-selective channel-flow recovery from finite-time thermal probes at nominal $Re_\tau=180$. (a) Evolved public-source state: $Q^+=0.0025$ coloured by $u'/u_\tau$, with an $x/h=0$ slice of the mean-removed $G_y$ scalar normalised by its slice RMS. (b) Streamwise-velocity correlation versus nearest-wall distance for repeated $G_y$, independent $G_y,G_x$, and thermal plus streamwise-velocity records at $Pr=0.7$. (c) Signed spectral correlations at $y^+=30$; contours require $C_{uu}\ge0.8$ and $E_{\rm sp}\le0.5$. Dotted lines mark the sensor band; grey cells fail the energy floor. (d,e) Prandtl-dependent recovery boundaries and independent conjugate-pair counts. (f) Full three-component fluctuation errors for four states: points show windows and bars their RMS. The dashed line is the control-subspace floor. Each design has two records, $16$ internal planes, $32\times32$ pixels and ten times over $T^+=18$. Grey marks locate sensor planes. Initial velocities are from \citet{Portero2025}; scalar evolution and inversions are computed here. Dashed $Pr=7$ curves are finite-band tests with unresolved full scalar gradients.}\label{fig5}
\end{figure}

The two thermal orientations sample different parts of the channel motion. A wall-normal gradient generates scalar fluctuations through $-G_yv$, encoding transport across the channel, whereas the streamwise gradient supplies a direct contribution $-G_xu^{\prime}$ after removal of the horizontal mean. It therefore also samples the streamwise streak fluctuations visible in Figure~\ref{fig5}(a). Their complementary forcing helps explain the improvement over repeated wall-normal probes in panels (b,c).

The correlations in Figure~\ref{fig5}(b,c) are computed from fluctuations. At fixed wall distance, define the signed phase-sensitive correlation
\begin{equation}
C_{uu}(k_x,k_z;y)=\frac{\operatorname{Re}\langle\widehat u_{\rm DNS}^*\widehat u_{\rm rec}\rangle_s}
{\sqrt{\langle|\widehat u_{\rm DNS}|^2\rangle_s\langle|\widehat u_{\rm rec}|^2\rangle_s}},
\label{eq:phase_correlation}
\end{equation}
where $\langle\cdot\rangle_s$ pools four windows, six evaluation instants and reflected half-channels before forming the ratio. The times are correlated. The accompanying spectral error is
\begin{equation}
E_{\rm sp}^2=\frac{\langle|\widehat u_{\rm rec}-\widehat u_{\rm DNS}|^2\rangle_s}
{\langle|\widehat u_{\rm DNS}|^2\rangle_s}.
\label{eq:spectral_error}
\end{equation}
A mode is counted as recovered only if $C_{uu}\ge0.8$, $E_{\rm sp}\le0.5$ and its true energy exceeds $10^{-5}$ of the maximum at that wall distance. The joint criterion rejects a correlated but incorrectly scaled estimate.

At $y^+=30$, repeated thermal, independent thermal and velocity-assisted designs recover $1$, $306$ and $310$ independent conjugate wavevector pairs out of $312$ in the measured band. None passes outside that band. Thus the gain concerns resolved-band recovery rather than demonstrated super-resolution. 
Figure~\ref{fig5}(d) extends the finite-band comparison to $Pr=1,7$, but the high-$Pr$ scalar gradients remain unresolved under the checks in Section~\ref{sec:verify_channel}.
Figure~\ref{fig5}(e) quantifies the number of independently 
recovered conjugate wavevector pairs as a function of 
wall distance. The non-monotonic variation reflects 
the combined effects of the spatial organisation of 
turbulent fluctuations, local scalar transport and 
the distribution of observation planes. In particular, 
the sensitivity to a velocity mode depends on how its 
induced scalar perturbation is transported to the 
measurement locations before being attenuated by thermal 
diffusion. Independent gradient orientations improve 
directional coverage, but the recoverable spectral 
content remains constrained by the sensor bandwidth 
and the wall-normal observation geometry. Figure~\ref{fig5}(f) compares the full three-component velocity 
fluctuation errors across the four channel-flow states. 
The corresponding RMS errors are 0.838, 0.524 and 0.514 
for the repeated-gradient, independent-gradient and 
velocity-assisted configurations, respectively. Independent 
thermal probes reduce the reconstruction error by 37.45\% 
relative to repeated gradients, approaching the accuracy 
of the velocity-assisted configuration. Physically, the 
complementary scalar forcing terms provide sensitivity 
to different components of turbulent motion, thereby 
reducing the ambiguity associated with a single gradient 
orientation. The remaining discrepancy reflects finite 
thermal sensitivity, measurement noise and restrictions 
of the inverse control space. The dashed line indicates 
the irreducible projection error associated with the 
prescribed control subspace. The error denominator 
excludes the known mean flow and includes all represented 
reference scales, including those outside the inverse 
control band. The present single-$Re_\tau$ dataset supports conditional scale selectivity, without establishing a universal turbulent recovery exponent.

The sharp recovery boundary near the dotted limits in Figure~\ref{fig5}(c) reflects the sensor bandwidth. Within that band, scalar production, transport and the distances to the observation planes govern the available signature. At a fixed-temperature wall, the scalar perturbation vanishes despite nonzero wall shear; a weak local temperature signal therefore cannot by itself be interpreted as weak vortical motion.

\subsection{Weak coupling and nuisance parameters set the finite-noise boundary}\label{sec:results_limits}
\begin{figure}[!htbp]
\centering\includegraphics[width=\textwidth]{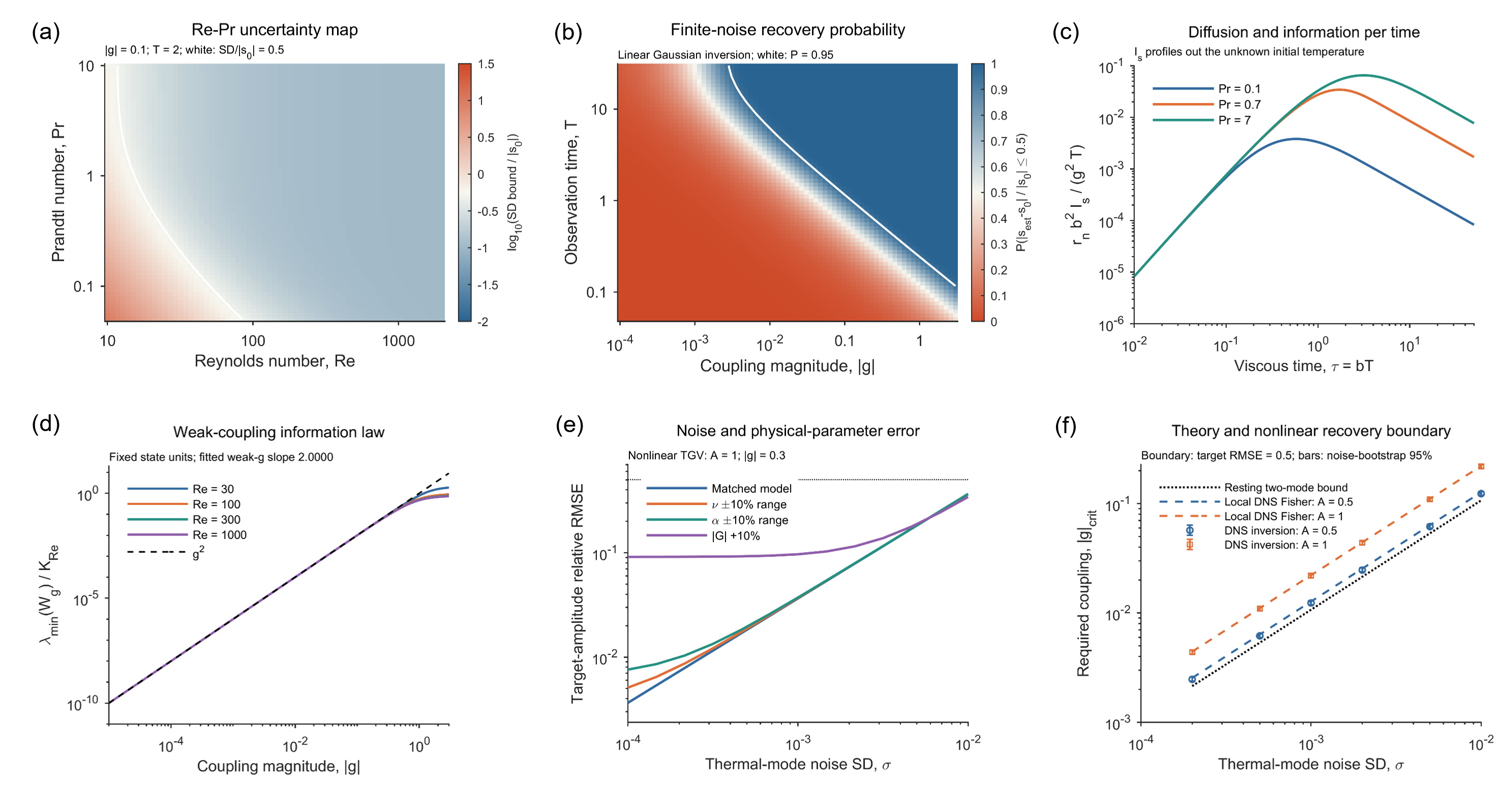}
\caption{Conditional recovery limits and robustness. (a) Reduced-model relative SD bound for shear with unknown initial thermal amplitude over $Re,Pr$; the contour is $0.5$, $|g|=0.1$ and $T=2$. (b) Exact efficient linear-Gaussian probability of estimating shear within $50\%$ against coupling and continuous duration; the contour is $95\%$. (c) Profiled information per time, $r_nb_s^2\mathcal I_s/(g^2T)$, versus $b_sT$. (d) The smallest Gramian eigenvalue divided by its weak-coupling coefficient, compared with $g^2$. (e) Actual nonlinear target-amplitude RMSE at $A=1$, $|g|=0.3$, for matched physics, $\nu\pm10\%$, $\alpha\pm10\%$ and model gradient $10\%$ too large. Shading spans transport-error signs and lines show the larger RMSE. (f) Coupling required for relative RMSE $0.5$: resting two-mode bound, local DNS predictions and actual inversions for $A=0.5,1$. Bars are conditional noise-bootstrap $95\%$ intervals. DNS estimates only $(h_0,s_0)$, using $64^3$ dictionaries, $96^3$ observations and $128^3$ checks. Cross-noise curves use exact scalar-amplitude homogeneity.}\label{fig6}
\end{figure}

Figure~\ref{fig6}(a--d) evaluates equation~\eqref{eq:twomode} at $k^2=24$ using fixed physical coordinates $(h_0,s_0)$. The unknown thermal amplitude is profiled out, giving the exact information $\mathcal I_s$ in equation~\eqref{eq:profile_information}. The relative standard-deviation bound is $\delta_s=(|s_0|\sqrt{\mathcal I_s})^{-1}$. For an efficient unbiased linear-Gaussian estimator \citep{Kay1993}, the probability of relative error at most $\varepsilon_r$ is
\begin{equation}
P(|\widehat s_0-s_0|\le\varepsilon_r|s_0|)
=\operatorname{erf}\!\left(\frac{\varepsilon_r|s_0|\sqrt{\mathcal I_s}}{\sqrt2}\right).
\label{eq:linear_probability}
\end{equation}
The maps use $\varepsilon_r=0.5$, $s_0=0.073$ and $r_n=\sigma^2\Delta t$ with $\sigma=0.002$, $\Delta t=0.1$. This is a reduced-model parameter sweep. Varying continuous duration accumulates data at fixed noise intensity. The limits in equation~\eqref{eq:profile_limits} explain the interior optimum of $\mathcal I_s/T$, while $\mathcal I_s$ itself remains non-decreasing. Figure~\ref{fig6}(d) separately tests $\lambda_{\min}(\bm W_g)\sim Kg^2$ at weak coupling. Fitted exponents are $1.99999989$--$1.99999997$.

The uncertainty map compares the survival of the velocity forcing with the survival of its thermal record. At fixed wave number, increasing $Re$ weakens both viscous and thermal damping, while increasing $Pr$ at fixed $Re$ weakens only thermal damping. Profiling the unknown initial temperature additionally removes any shear-induced response that could be explained by an initial thermal offset, so a large scalar amplitude alone need not imply strong shear information.

The nonlinear comparison estimates a two-parameter target in a known Taylor--Green background:
\begin{equation}
\bm u_0=A\bm u_{\rm TG}+s_0\bm e\varphi(\xx),\qquad
\theta_0=h_0\varphi(\xx),\qquad
\varphi=\sqrt2\cos(\kk\cdot\xx),
\label{eq:nonlinear_target}
\end{equation}
where $\kk=(2,2,4)$, $\bm e=(-1,1,0)/\sqrt2$, $\bm G=-g\bm e$, $A=0.5$ or $1$, $Re=300$ and $Pr=0.7$. The true $s_0=0.073$ lies between dictionary knots. $h_0=0$ is unknown to the estimator. The sole measurement is $\langle\theta,\varphi\rangle$ at $21$ times from $0$ to $2$. At candidate $s$, passive-scalar linearity gives $\bm y=g\bm F(s)+h\bm B_T(s)+\bm n$. These two computational bases form one scalar record. At true $h_0=0$, the local profiled information is
\begin{equation}
\mathcal I_s^{\rm DNS}=g^2\bm F_s^*\bm W_n
\left[\bm I-\bm B_T(\bm B_T^*\bm W_n\bm B_T)^{-1}\bm B_T^*\bm W_n\right]\bm F_s,
\quad \bm F_s=\partial_s\bm F,
\label{eq:DNS_profile_information}
\end{equation}
with $\bm W_n=\bm\Sigma^{-1}$. Actual inversion eliminates $h$ by variable projection \citep{Golub1973} and searches $s\in[-0.3,0.3]$ globally with local refinement. Comparisons use $1000$ independent paired noise vectors.

At noise SD $0.002$, relative shear RMSE $0.5$ requires coupling $0.02470$ for $A=0.5$ and $0.04394$ for $A=1$, with conditional noise-bootstrap $95\%$ intervals $[0.02379,0.02590]$ and $[0.04196,0.04564]$. Local DNS Fisher predictions are $0.02546$ and $0.04430$, compared with $0.02143$ in the resting two-mode model. Increasing background amplitude raises the observed coupling requirement by approximately $78\%$ with unchanged target units. Advection and nonlinear deformation modify the measured signature, so stronger flow need not be easier to infer. Figure~\ref{fig6}(e) varies $\nu$ and $\alpha$ independently by $\pm10\%$ and the model gradient by $+10\%$.

These parameter errors act through different physical mechanisms: gradient error rescales the scalar source, viscosity error changes the velocity history, and thermal-diffusivity error changes the persistence of the generated contrast. If the resulting trace discrepancy resembles a change in the target shear, the inverse can compensate by shifting its amplitude. Such systematic error remains as measurement noise is reduced, explaining the low-noise departures from the matched-model trend in Figure~\ref{fig6}(e).

Passivity and true $h_0=0$ make the profiled objective depend exactly on $\sigma/|g|$. Rescaling this ratio produces the cross-noise boundaries in Figure~\ref{fig6}(f), without new DNS at each point. Bootstrap intervals describe noise sampling at fixed background. At weak coupling, bounded estimates can be biased and need not attain an unbiased local Cram\'er--Rao bound; Figure~\ref{fig12} checks this separately. These results concern the declared two-amplitude target.

\FloatBarrier

%% file: sections/08_verification.tex
\section{Quantitative analysis}\label{sec:verification}
Discretisation error, inverse-solver accuracy and statistical uncertainty test different aspects of reconstruction. The following checks therefore assess each benchmark on its own state and measurement spaces. Temperature-trace agreement alone does not certify velocity derivatives, and an accurate discrete adjoint does not establish uniqueness or a global optimisation minimum. All numerical values in this section are the checks reported for the supplied calculations.

\subsection{Nonlinear mechanism: balances, onset order and full-field convergence}\label{sec:verify_activation}
\begin{figure}[!htbp]
\centering\includegraphics[width=\textwidth]{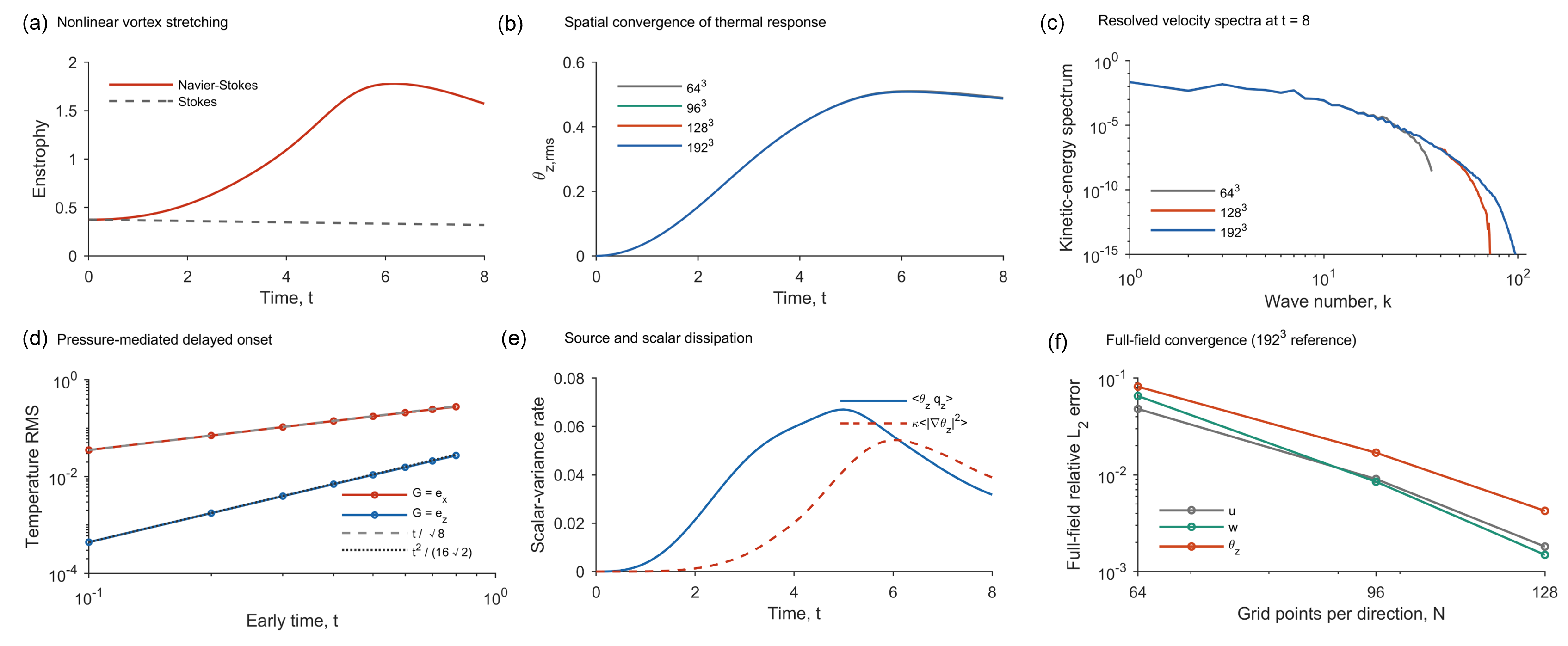}
\caption{Verification of nonlinear thermal visibility in figure~\ref{fig1}. (a) Enstrophy for Navier--Stokes and Stokes evolution. (b) Vertical-gradient thermal RMS on $64^3$, $96^3$, $128^3$ and $192^3$ grids. (c) Absolute kinetic spectra at $t=8$. (d) Early thermal RMS against $t/\sqrt8$ and $t^2/(16\sqrt2)$ for streamwise and vertical gradients. (e) Vertical-probe scalar-variance production and dissipation. (f) Full-field relative $L^2$ errors in streamwise velocity, vertical velocity and vertical-probe scalar against $192^3$, retaining energy beyond coarser cutoffs. A separate $96^3$ time-step test isolates temporal error. Temperature labels indicate imposed-gradient configurations. Parameters match Figure~\ref{fig1}.}\label{fig7}
\end{figure}

The periodic incompressible enstrophy balance is
\begin{equation}
	\frac12\frac{\dd}{\dd t}\langle|\bm\omega|^2\rangle
	=\langle\omega_i\omega_j\partial_ju_i\rangle
	-\nu\langle|\nabla\bm\omega|^2\rangle.
	\label{eq:enstrophy_balance}
\end{equation}
Figure~\ref{fig7}(a) compares the enstrophy evolution 
under nonlinear Navier--Stokes and linear Stokes dynamics. 
The nonlinear enstrophy increase reflects the stretching 
of existing vorticity against viscous destruction, 
whereas the absence of vortex stretching in Stokes 
evolution results in purely dissipative decay.
Figure~\ref{fig7}(b) compares the temporal evolution of 
the vertical-gradient thermal RMS on the $64^3$, $96^3$, 
$128^3$ and $192^3$ grids, providing a direct assessment 
of the spatial convergence of the nonlinear thermal 
response. The absolute kinetic-energy spectra in 
figure~\ref{fig7}(c) provide complementary evidence 
of spatial resolution, indicating that the $128^3$ 
grid adequately captures the energetically significant 
scales and the spectral decay towards the dissipative 
range compared with the $192^3$ reference.
Figure~\ref{fig7}(d) verifies the pressure-induced 
thermal onset predicted by equation~\eqref{eq:TG_onset}. 
The agreement with the analytical short-time responses 
supports the distinction between direct thermal 
encoding by the initial streamwise velocity and delayed 
thermal encoding through pressure-induced vertical 
acceleration. The initial vertical-acceleration 
residual is $1.8\times10^{-15}$.
Figure~\ref{fig7}(e) examines the scalar-variance 
production and dissipation terms in 
equation~\eqref{eq:scalar_variance_balance}. 
The thermal maximum obeys a balance distinct from 
that governing enstrophy: scalar variance stops 
increasing when production 
$\langle\theta_q q_{\rm obs}\rangle$ equals diffusive 
dissipation. Its peak therefore need not coincide 
with the enstrophy peak in figure~\ref{fig7}(a). 
The integrated kinetic-energy and scalar-variance 
balances have relative discrepancies of 
$2.1\times10^{-5}$ and $2.9\times10^{-4}$, respectively, 
using output-time trapezoidal integration.
Figure~\ref{fig7}(f) quantifies the full-field spatial 
discretisation errors. Against the $192^3$ reference 
at $t=8$, the $128^3$ streamwise-velocity, 
vertical-velocity and vertical-gradient scalar errors 
are approximately $0.181\%$, $0.149\%$ and $0.424\%$, 
respectively. The vorticity error is $1.57\%$, and 
the largest scalar-gradient error is $3.44\%$. 
The larger errors in derivative-based quantities 
are consistent with the wavenumber weighting in 
equation~\eqref{eq:vorticity_error_weight}. 
A separate $96^3$ calculation with $\Delta t=0.02$ 
and $0.01$ gives field differences of order $10^{-7}$. 
The minimum $k_{\max}\eta_K$ is $1.77$, with 
$\eta_K=(\nu^3/\varepsilon_d)^{1/4}$, where 
$\varepsilon_d$ is the kinetic-energy dissipation rate. 
Complete-field norms retain reference energy beyond 
the coarser cutoff. Together, the spectral agreement, 
grid convergence, temporal refinement and physical 
balance checks support the numerical robustness of 
the nonlinear thermal activation mechanism at finite 
$Re$, without assuming an inertial-range scaling.

\FloatBarrier

\subsection{Modal inverse: exact null directions, covariance and matrix-free checks}\label{sec:verify_modal}

\begin{figure}[!htbp]
\centering\includegraphics[width=\textwidth]{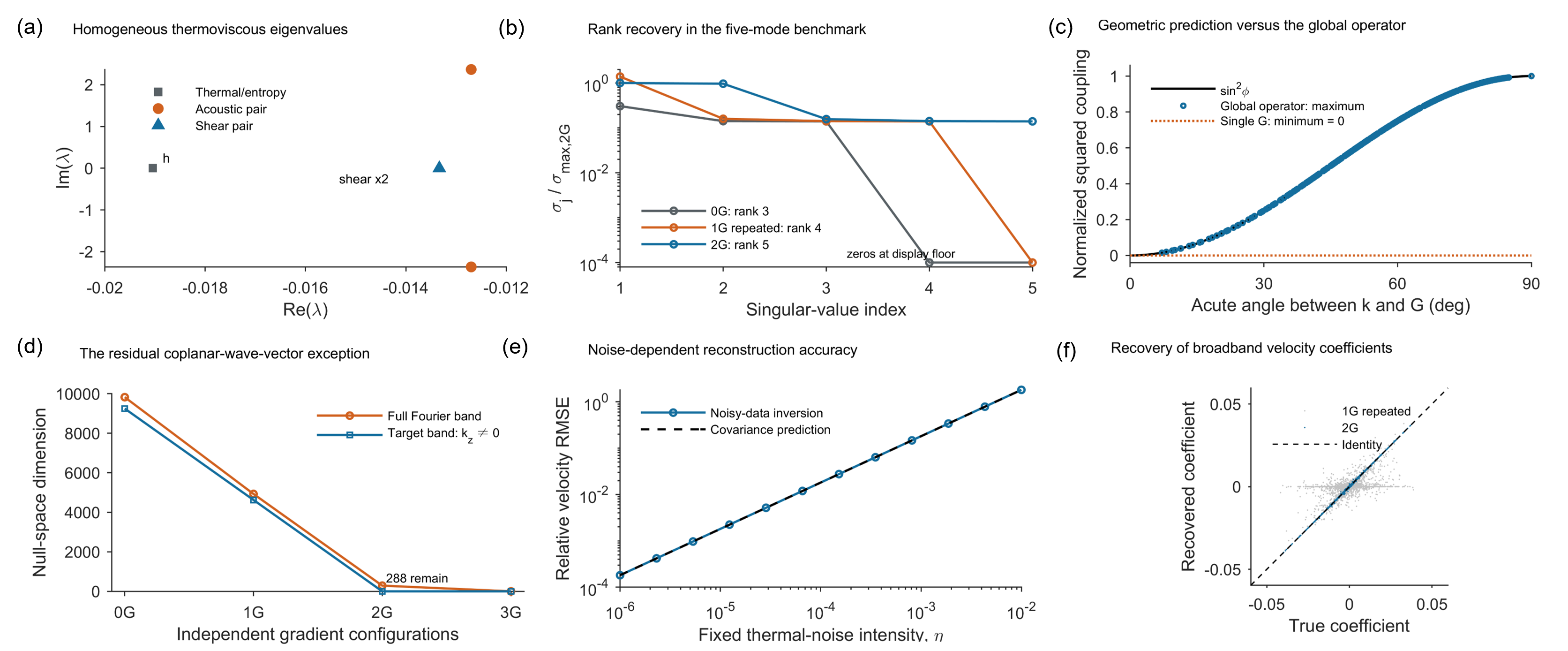}
\caption{Spectral geometry and modal-inverse checks.
		(a) Homogeneous thermoviscous eigenvalues with the 
		degenerate shear pair.
		(b) Whitened singular spectra for zero gradient, 
		repeated gradient and independent gradients, with 
		complex ranks 3, 4 and 5; zeros use a display floor.
		(c) Maximum single-gradient shear coupling versus 
		$\sin^2\phi$, after removing temporal, noise and 
		excitation factors; the complementary transverse 
		polarisation remains unobservable.
		(d) Real null-space dimensions in the complete nonzero 
		Fourier band and the $k_z\neq0$ target. Two orthogonal 
		gradients (e.g. along $x$ and $y$) leave 288 null 
		directions in the prescribed complete Fourier band.
		(e) Actual two-gradient RMSE versus continuous-time 
		noise scale and covariance prediction.
		(f) Recovered versus true broadband coefficients.
		Noise draws are paired across designs with unchanged 
		marginal statistics. The global inverse uses 
		forward/adjoint actions without constructing a 
		dense DNS Gramian.}\label{fig8}
\end{figure}

The degenerate shear eigenvalues in Figure~\ref{fig8}(a) coexist 
with recoverability of both shear amplitudes when the 
observation configurations are independent. The whitened 
singular spectra in Figure~\ref{fig8}(b) demonstrate the progressive 
removal of unobservable directions, with complex ranks of 
3, 4 and 5 for zero-gradient, repeated-gradient and 
independent-gradient configurations, respectively. 
The geometric coupling shown in Figure~\ref{fig8}(c) confirms 
the $\sin^2\phi$ dependence of the squared maximum 
single-gradient shear coupling, while the complementary 
transverse polarisation remains unobservable. 
Figure~\ref{fig8}(d) quantifies the corresponding real null-space 
dimensions. In the complete nonzero Fourier band, these 
dimensions are 9824, 4924, 288 and zero for zero, one, 
two and three gradient orientations, respectively. 
On the prescribed $k_z\neq0$ target, they are 9248, 
4624, zero and zero. These results confirm the coplanar 
exception in equation~\eqref{eq:projected_det} and demonstrate that a third 
independent gradient orientation supplies the missing 
velocity projection, rather than merely increasing 
temporal sampling.

The broadband least-squares solver LSQR \citep{PaigeSaunders1982} acts on $591872$ real whitened observations and $9248$ unknowns. Forward/adjoint dot-product discrepancies are below $6.0\times10^{-15}$. LSQR and an independent Fourier-block solution agree to $1.35\times10^{-8}$ in relative norm. The $64/128$-node temporal quadrature difference is at roundoff. Rows carry $\sqrt{w_t}/\eta_n$ at fixed continuous-time noise scale, so more quadrature nodes do not create information. Projection onto the known signal-bearing temporal shapes preserves Fisher information. Direct and projected Gramian actions agree below $3.1\times10^{-16}$.

Figures~\ref{fig8}(e,f) compare actual coefficient inversions with covariance predictions. Their agreement tests the specified linear noise model. Rank-zero directions retain deterministic projection bias under a minimum-norm inverse and are distinct from the finite-noise variance of measured directions.

\FloatBarrier

\subsection{Couette flow: stable operators and parallel pathways}\label{sec:verify_couette}

\begin{figure}[!htbp]
\centering\includegraphics[width=\textwidth]{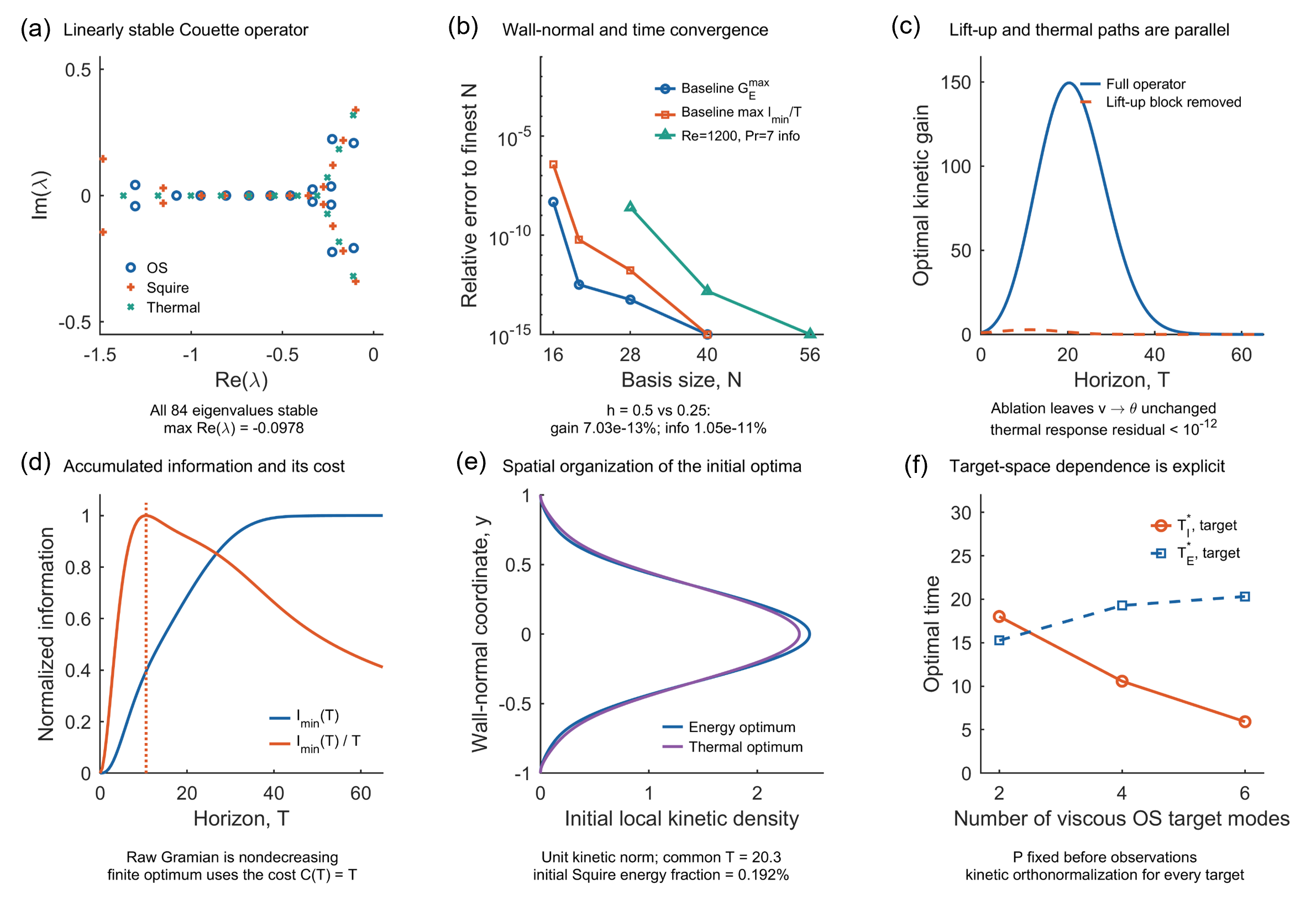}
\caption{Couette operator checks and target dependence. (a) Stable Orr--Sommerfeld, Squire and thermal spectra; strongly damped eigenvalues are omitted from the display. (b) Wall-normal convergence of kinetic gain and information efficiency, including $Re=1200$, $Pr=7$; zeros use a display floor. (c) Gain with and without the $v\to\eta$ lift-up block; $v\to\theta$ remains unchanged. (d) Normalised accumulated weakest-direction information and information per time. (e) Initial wall-normal kinetic-energy density of energy-optimal and best-observed states at the same horizon. (f) Energy and information optima for two, four and six kinetic-orthonormal viscous Orr--Sommerfeld target modes. Parameters match Figure~\ref{fig3}. The lift-up ablation is an operator diagnostic. Changing target size is distinct from numerical refinement.}\label{fig9}
\end{figure}

Boundary-conforming Legendre--Galerkin spaces 
\citep{Canuto2006} enforce $v=D_yv=0$ and 
$\eta=\theta=0$ exactly at the walls.
Independent positive quadrature and Lyapunov integration 
of the finite-time Gramian differ by approximately 
$2.0\times10^{-13}$. 
Figure~\ref{fig9}(b) shows the convergence of kinetic gain and 
information efficiency with increasing wall-normal 
basis resolution. At the demanding parameter combination 
of $Re=1200$ and $Pr=7$, increasing the wall-normal basis 
size from 28 to 56 changes the information efficiency 
by only $2.5\times10^{-9}$. 
These convergence results support the numerical accuracy 
of the discretised linear model.

As shown in Figure~\ref{fig9}(c), deleting only the 
$v\rightarrow\eta$ block in equation~\eqref{eq:couette_OSST} reduces 
the maximum kinetic gain from 149.50 to 7.03, while 
leaving the $v\rightarrow\theta$ pathway unchanged. 
The triangular structure explains this ablation: 
$v$ drives both downstream states, with neither 
feeding back onto $v$. At $Pr=1$, zero initial 
$\eta$ and $\theta$ additionally imply 
$\eta=\mathrm{i}\beta_z S\theta/G$ in the original 
coupled system. This identity demonstrates that 
lift-up can alter kinetic-energy amplification 
substantially without adding a thermal observation 
pathway. Figure~\ref{fig9}(d) confirms that accumulated 
information is non-decreasing and that a finite 
maximum arises only after division by the acquisition 
time cost.
Figure~\ref{fig9}(e) compares the initial wall-normal 
kinetic-energy distributions of the energy-optimal 
and best-observed disturbances at the same time 
horizon. Their different spatial distributions 
provide a physical manifestation of the geometric 
misalignment quantified in Figure~\ref{fig3}(g), reflecting 
the distinct optimisation objectives of kinetic 
amplification and thermal observation. Figure~\ref{fig9}(f) 
examines the dependence of the energy-optimal and 
information-optimal horizons on the number of 
prescribed target modes. Varying the target dimension 
changes the admissible initial-state subspace and 
hence the inference task, whereas increasing the 
Galerkin basis resolution refines the discretisation 
without changing the prescribed target.

\FloatBarrier

\subsection{Nonlinear inversion: discrete adjoints and withheld dynamical metrics}\label{sec:verify_nonlinear}
At the final forecast time, the $128^3/256^3$ true-field differences are $0.185\%$ for velocity and $1.972\%$ for vorticity. Time-step halving gives $9.8\times10^{-8}$ and $4.8\times10^{-7}$. The main-grid minimum $k_{\max}\eta_K$ is $1.764$ and the largest high-wave-number enstrophy fraction is $0.00550$. Against the complete $256^3$ velocity reference, repeated/two-gradient reconstructions have velocity errors $5.459\%/1.700\%$ and vorticity errors $11.551\%/3.936\%$. This is a reference-grid evaluation of the reconstructed states, not another inverse solved at $256^3$.

\begin{figure}[!htbp]
\centering\includegraphics[width=\textwidth]{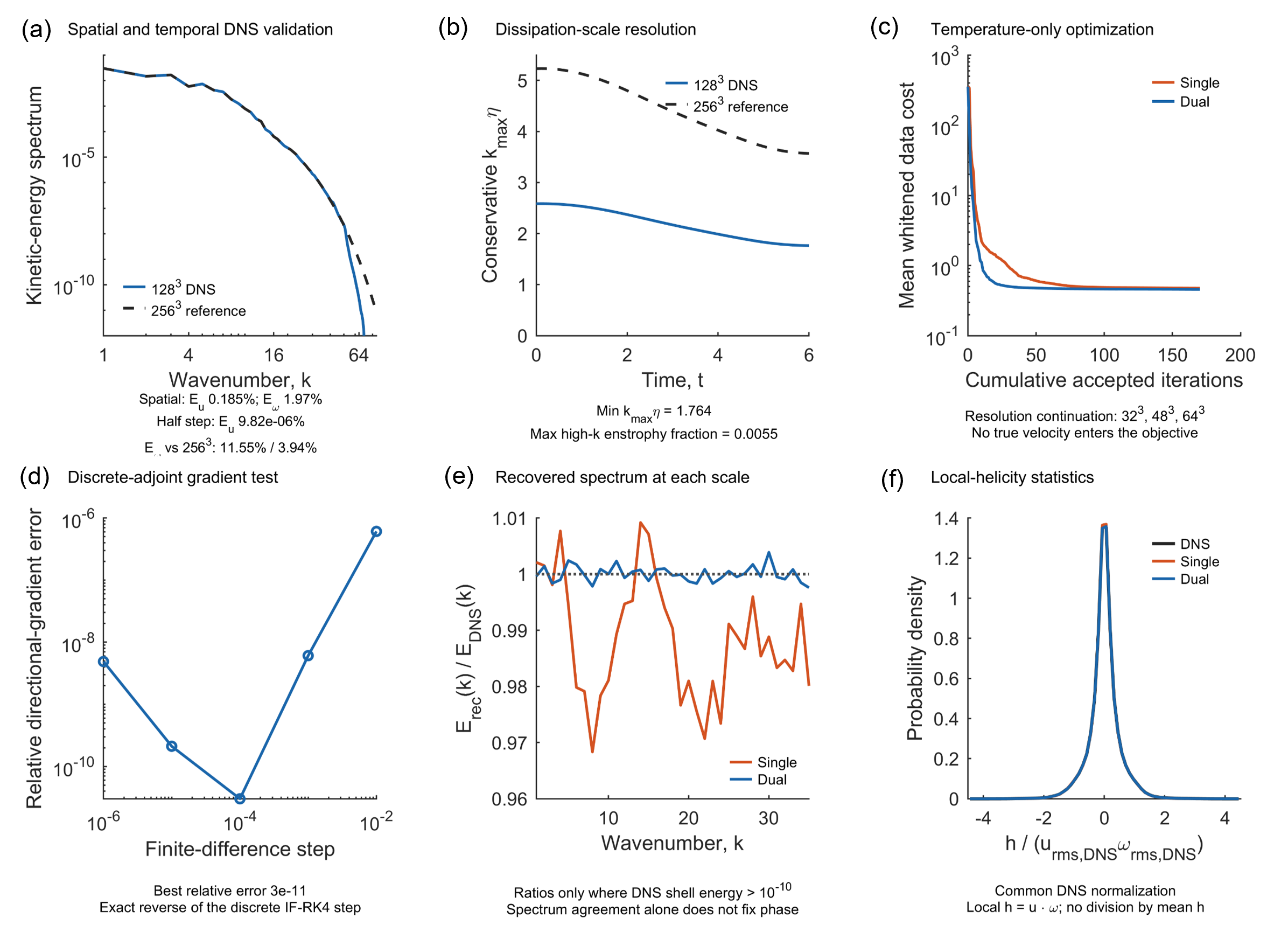}
\caption{Resolution, optimisation and dynamical checks for Figure~\ref{fig4}. (a) $128^3/256^3$ true spectra, spatial and half-step errors, and reconstructed-vorticity errors against $256^3$. (b) $k_{\max}\eta_K$ and coarse-grid enstrophy-tail fraction. (c) Thermal data cost during $32^3\to48^3\to64^3$ inverse continuation. (d) Central-difference check of the complete discrete adjoint. (e) Recovered-to-true shell-energy ratios above the true-energy floor. (f) Local-helicity densities using a common true-flow $u_{\rm rms}\omega_{\rm rms}$ scale. Inversions share prior, data count, noise and iteration caps. The high-resolution run supplies a velocity reference. Statistics are interpreted alongside physical-space errors and mask overlap.}\label{fig10}
\end{figure}

For a control direction $\boldsymbol{d}$, the full 
discrete-adjoint gradient check \citep{GilesPierce2000}
compares
\begin{equation}
	D_{\epsilon}J=
	\frac{J(\boldsymbol{a}+\epsilon\boldsymbol{d})
		-J(\boldsymbol{a}-\epsilon\boldsymbol{d})}
	{2\epsilon}
	\quad \text{with} \quad
	\boldsymbol{d}^{\mathrm{T}}\nabla J(\boldsymbol{a}).
\end{equation}
Figure~\ref{fig10}(d) shows the relative discrepancy between 
the finite-difference and discrete-adjoint gradients, 
which reaches $3.0\times10^{-11}$ at intermediate 
$\epsilon$. The observation-transpose residual is 
$1.0\times10^{-17}$. Together, these checks verify 
the numerical consistency of the propagation, 
projection and observation operations.
Figure~\ref{fig10}(c) presents the evolution of the thermal 
data cost during the multiresolution inverse 
continuation. Both inversions stop at their prescribed 
iteration caps. Their optimisation histories depend 
only on the thermal observations and the prescribed 
prior, without a truth-selected iterate or a 
demonstrated global optimum.
Figure~\ref{fig10}(e) compares the recovered-to-reference 
shell-energy ratios, providing a scale-dependent 
assessment of kinetic-energy recovery. Figure~\ref{fig10}(f) 
further examines the local-helicity density, which 
depends on the local amplitudes and relative alignment 
of velocity and vorticity. These complementary 
diagnostics supplement the physical-space errors 
and vortex-mask overlaps in Figure~\ref{fig4}, distinguishing 
spectral energy recovery from the spatial organisation 
of the reconstructed flow. No single diagnostic 
establishes uniqueness.

\FloatBarrier

The full-field comparison uses perturbation seed 41703 and paired noise seed 41719. It establishes conditional recovery for this trajectory. Variation across disturbances and noise realisations, sensitivity to the background and penalty, and data-only curvature along the resting null directions remain unquantified. The modal and two-amplitude noise trials concern lower-dimensional targets.
     
   \begin{figure}[!htbp]
   	\centering\includegraphics[width=\textwidth]{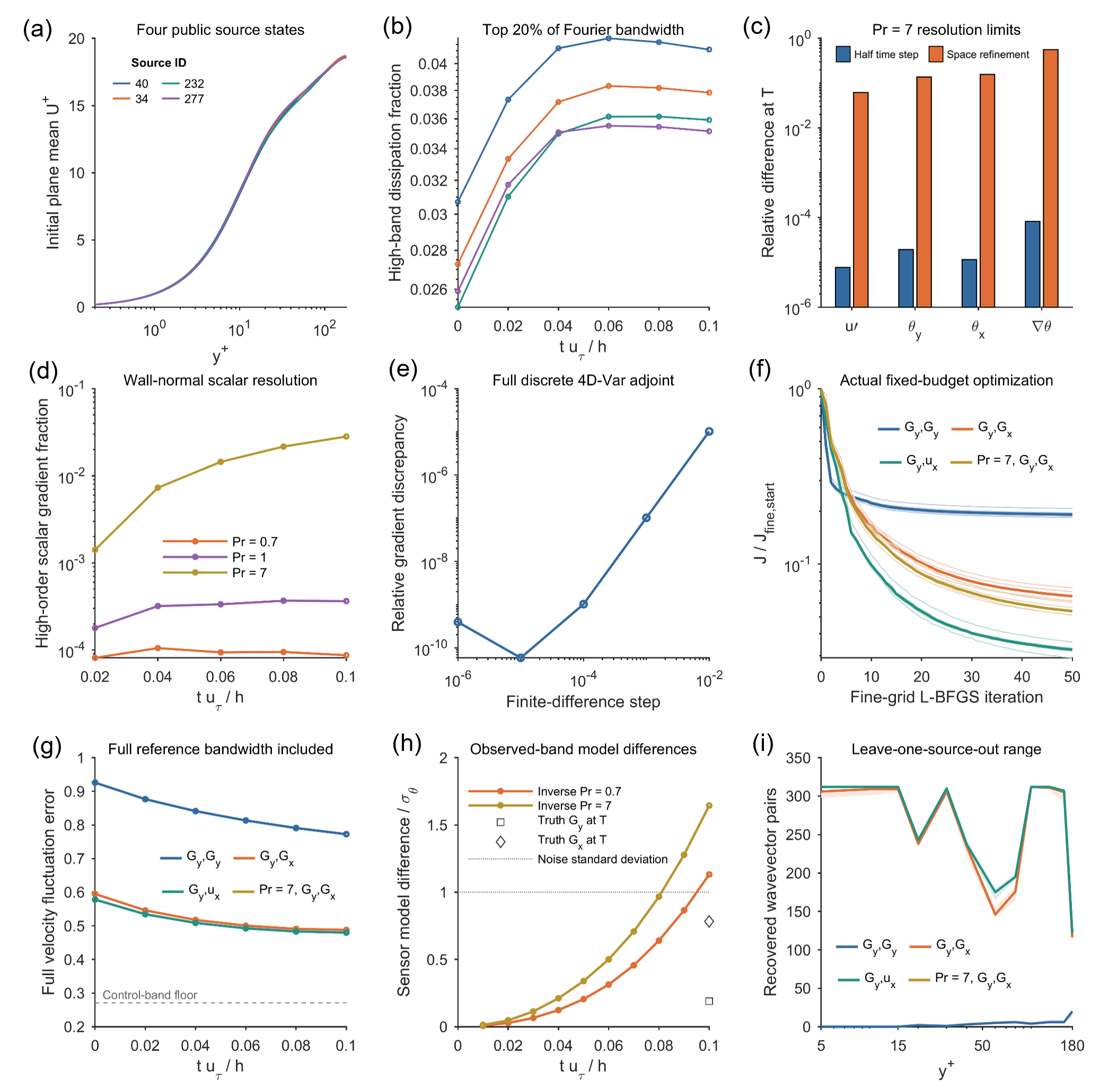}
   	\caption{Numerical checks for the finite-band channel inversions. (a) Known plane-mean profiles. (b) Fluctuation-dissipation fraction in the outermost $20\%$ of either horizontal band. (c) Time-step and spatial-refinement differences, from $256\times128$ and velocity/scalar dimensions $64/96$ to $384\times192$ and $80/128$; scalars have $Pr=7$ and the gradient bar shows the larger channel difference. (d) Scalar-gradient fraction in the highest $20\%$ of wall-normal Laplacian modes. (e) Full 4D-Var gradient test. (f) Fine-grid objectives: individual windows pale, medians bold. (g) Full-band fluctuation error and control-space floor. (h) Sensor-normalised observation differences after inverse-model refinement; square and diamond show separate final truth-grid comparisons. (i) Recovered-pair counts and leave-one-source-out ranges, with grey sensor-plane marks. Correlated times preclude independent-time confidence intervals. The $Pr=7$ gradient differences are approximately $54$--$56\%$.}\label{fig11}
   \end{figure}
   
\subsection{Channel flow: sensor-band evidence and unresolved high-$Pr$ scales}\label{sec:verify_channel}
The known initial mean velocity profiles are shown in 
figure~\ref{fig11}(a). Unknown fluctuations start from 
a zero prior. The horizontal main/reference Fourier-grid 
sizes are $256\times128$ and $384\times192$. 
Velocity/scalar wall-normal dimensions increase from 
$64/96$ to $80/128$. Initial public-source states are 
projected independently, so spatial differences include 
initial projection and subsequent evolution.
Figure~\ref{fig11}(b) quantifies the fraction of 
fluctuation dissipation contained in the outermost 
$20\%$ of either horizontal spectral band, providing 
a complementary diagnostic of small-scale velocity 
resolution.

Figure~\ref{fig11}(c) compares the temporal and spatial 
discretisation errors. At the end of the first window, 
velocity differs by $6.15\%$, the two $Pr=7$ scalar 
fields by $13.69\%$ and $15.69\%$, and scalar gradients 
by $55.79\%$ and $53.94\%$. Time-step halving changes 
velocity by $7.7\times10^{-6}$ and scalar fields by 
approximately $10^{-5}$. Small temporal error therefore 
does not establish spatial convergence. 
Figure~\ref{fig11}(d) further quantifies the contribution 
of the highest $20\%$ of wall-normal Laplacian modes 
to the scalar-gradient content. For $Pr>1$, the Batchelor 
scale $\eta_B=\eta_K/\sqrt{Pr}$~\citep{Batchelor1959} 
is smaller than the Kolmogorov scale. A grid resolving 
velocity need not resolve scalar gradients.

Fluid deformation can continue sharpening scalar 
filaments below the viscous length when thermal diffusion 
is weaker than momentum diffusion. Differentiation 
emphasises these fine scales, explaining why the 
scalar-gradient discrepancies in figure~\ref{fig11}(c) 
are much larger than those in temperature itself. 
The high-mode scalar-gradient fractions in 
figure~\ref{fig11}(d) provide complementary evidence 
of the resolution requirements associated with 
these fine scalar structures.

Figure~\ref{fig11}(e) verifies the accuracy of the 
complete discrete-adjoint gradient used in the 
nonlinear inversion, while figure~\ref{fig11}(f) 
shows the fine-grid objective histories for individual 
observation windows and their medians. These diagnostics 
assess gradient consistency and finite-budget optimisation, 
rather than global optimality.

Figure~\ref{fig11}(g) compares the full-band velocity 
fluctuation errors with the control-subspace projection 
floor. All main-reference velocity scales are retained 
in the fluctuation-error denominator. The dashed line 
represents the energy-orthogonal projection error of 
the prescribed control space, distinguishing the 
representation constraint from additional errors 
associated with finite thermal sensitivity, measurement 
noise and optimisation.

Figure~\ref{fig11}(h) assesses model discrepancies 
relative to the sensor-noise level in observation space. 
Endpoint truth-grid scalar differences are $0.190$ 
and $0.783$ sensor-noise SD for the two $Pr=7$ records. 
Refining the inverse forward model instead gives average 
endpoint observation differences of $1.132$ noise SD 
at $Pr=0.7$ and $1.644$ at $Pr=7$. Thus some model 
differences exceed sensor noise even in observation 
space, indicating that spatial discretisation may 
affect the inferred velocity despite small temporal 
integration errors.

Figure~\ref{fig11}(i) presents the recovered conjugate 
wavevector-pair counts together with the corresponding 
leave-one-source-out ranges. These ranges assess the 
sensitivity of the recovery statistics to the selection 
of the four initial windows, while the observation-plane 
locations provide spatial context for the wall-normal 
variation. Correlated within-window times are not 
independent samples. The channel evidence therefore 
concerns finite-band reconstruction under the stated 
noise, sensors, model and iteration budget. It does not 
establish converged fine scalar gradients, a universal 
wall-distance trend or Reynolds-number scaling.

\subsection{Recovery limits: trajectory, information and estimator checks}\label{sec:verify_limits}

\begin{figure}[!htbp]
\centering\includegraphics[width=\textwidth]{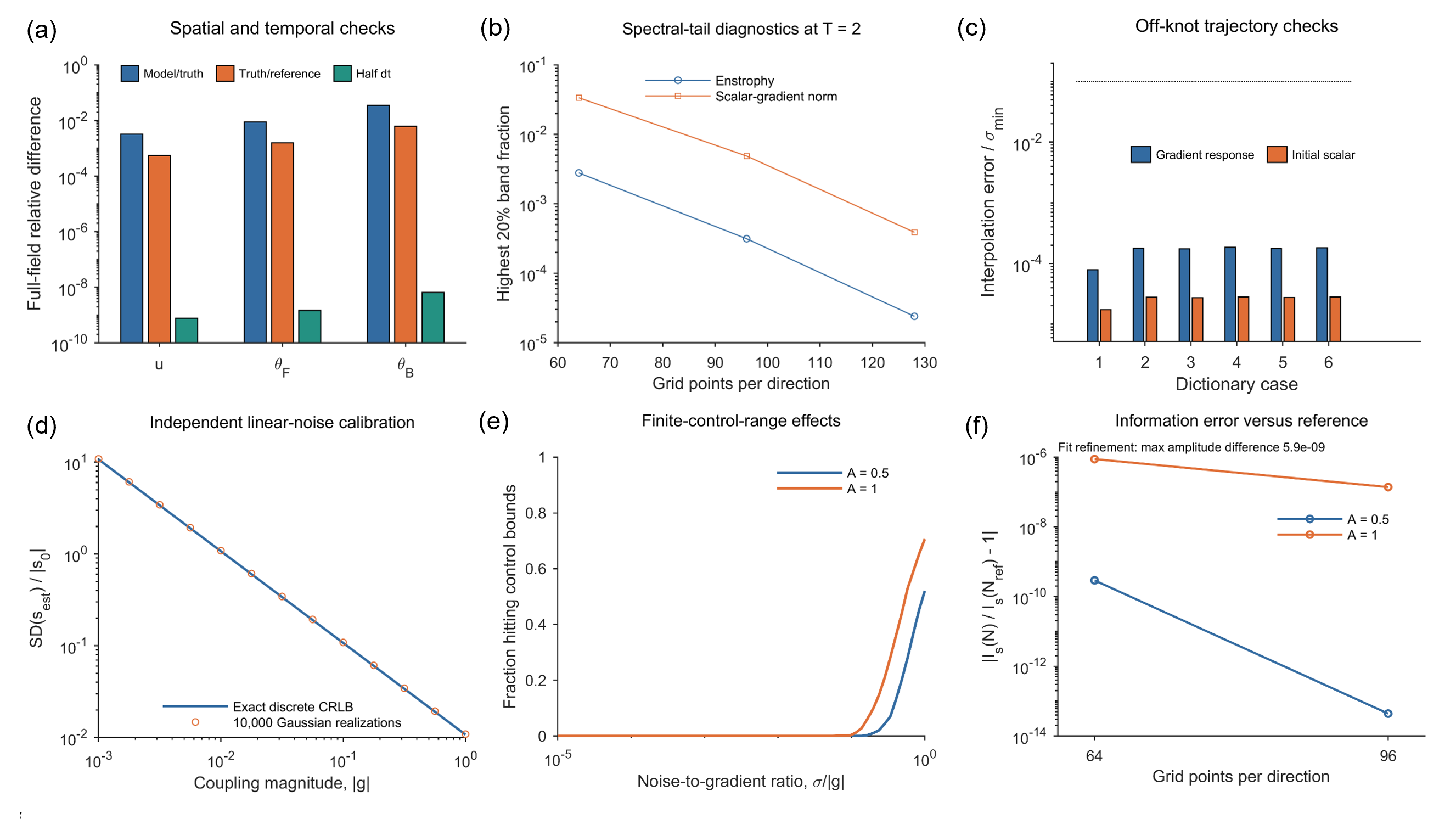}
\caption{Numerical and statistical checks for Figure~\ref{fig6}. (a) Complete-field model/truth, truth/reference and half-step differences, taking the larger over both backgrounds; scalars are the unit-gradient and unit initial-scalar responses. (b) Enstrophy and scalar-gradient fractions in the outermost $20\%$ of a coordinate band at $T=2$. (c) Off-knot trajectory errors in the unit-gradient response and initial-scalar response multiplied by $0.05$, scaled by the smallest noise SD, for matched $A=0.5,1$ and $\nu\pm10\%$, $\alpha\pm10\%$. (d) Independent linear-Gaussian inversions versus the exact discrete bound with unknown initial thermal amplitude. (e) Fraction of nonlinear estimates at control endpoints. (f) Relative profiled local-information errors on $64^3$, $96^3$ against $128^3$; reference self-errors are omitted. Full-reference energy, interpolation accuracy, endpoint bias and conditional noise sampling are assessed separately.}\label{fig12}
\end{figure}

The target-amplitude calculations use $64^3$ model 
dictionaries, $96^3$ truth observations and $128^3$ 
references. Figure~\ref{fig12}(a) compares the spatial and temporal 
discretisation errors using complete-reference-grid norms 
that retain energy beyond the coarser cutoff. The largest 
truth/reference differences are $0.0543\%$ in velocity, 
$0.1562\%$ in the unit-gradient scalar and $0.6221\%$ 
in the transported unit initial-scalar basis. The largest 
half-step field difference is $6.54\times10^{-9}$. 
Figure~\ref{fig12}(b) complements these direct comparisons by 
quantifying the enstrophy and scalar-gradient fractions 
in the high-wavenumber spectral tails. These quantities 
provide a more sensitive assessment of small-scale 
resolution than field-based errors alone.
Figure~\ref{fig12}(c) tests off-knot trajectories for all six 
matched and perturbed-physics dictionaries, since the 
true amplitude $s_0=0.073$ is not a dictionary node. 
This comparison assesses the accuracy of the interpolated 
thermal responses used in the target-amplitude inversion.
As shown in figure~\ref{fig12}(d), independent linear-Gaussian 
inversions reproduce the exact discrete bound for the 
same 21 sample times and unknown initial temperature. 
Continuous-time information is therefore not substituted 
for the discrete nonlinear experiment.
Figure~\ref{fig12}(e) quantifies the fraction of nonlinear 
estimates reaching the imposed control endpoints 
$[-0.3,0.3]$. At weak signal, insufficient thermal 
sensitivity increases the occurrence of endpoint 
estimates, introducing potential estimation bias. 
Their RMSE need not equal an unbiased Cram\'er--Rao bound.
Figure~\ref{fig12}(f) examines the spatial convergence of the 
profiled local DNS information, with the largest 
truth/reference discrepancy below $1.4\times10^{-7}$. 
The information itself has a separate amplitude-search 
refinement discrepancy of approximately $6.0\times10^{-9}$. 
Together, these checks distinguish the analytical 
quadratic information law, numerically converged local 
sensitivity and actual constrained recovery for the 
two-parameter target.

\FloatBarrier